\documentclass[%
 reprint,
 nobalancelastpage,
 superscriptaddress,
 amsmath,amssymb,
 aps, physrev,
]{revtex4-2}
\usepackage[dvipsnames]{xcolor}
\usepackage[
    colorlinks=true,
    linkcolor=NavyBlue,
    citecolor=NavyBlue,
    urlcolor=NavyBlue
]{hyperref}
\usepackage{physics}
\usepackage{kotex}
\usepackage{graphicx}
\usepackage{dcolumn}
\usepackage{bm}
\usepackage{amsmath,amssymb,amsthm,mathtools}
\newtheorem{definition}{Definition}
\newtheorem{theorem}{Theorem}
\newtheorem*{theorem*}{Theorem}
\newtheorem{lemma}{Lemma}

\newtheorem{corollary}{Corollary}
\newtheorem{proposition}{Proposition}
\usepackage[colorinlistoftodos]{todonotes}
\usepackage[ruled,vlined,linesnumbered]{algorithm2e}
\DontPrintSemicolon
\SetKwInput{KwIn}{Input}
\SetKwInput{KwOut}{Output}
\SetKwInput{KwPromise}{Promise}

\newcommand{\primedsum}{\sideset{}{^{\textstyle\prime}}\sum}
\newcommand{\dprimedsum}{\sideset{}{^{\textstyle\prime\prime}}\sum}
\begin{document}

\preprint{APS/123-QED}

\title{Two-dimensional brickwork circuits form approximate unitary 2-designs in logarithmic depth}

\author{Gyungmin Cho}
\affiliation{Department of Physics, Korea Advanced Institute of Science and Technology, Daejeon 34141, Republic of Korea}
\author{Byeongseon Go}
\affiliation{NextQuantum Innovation Research Center, Department of Physics and Astronomy, Seoul National University, Seoul 08826, Republic of Korea}
\author{Hyunseok Jeong}
\affiliation{NextQuantum Innovation Research Center, Department of Physics and Astronomy, Seoul National University, Seoul 08826, Republic of Korea}
\author{Youngrong Lim}
\email{sshaep@gmail.com}
\affiliation{Department of Physics, Chungbuk National University, Cheongju 28644, Republic of Korea}
\author{Changhun Oh}
\email{changhun0218@gmail.com}
\affiliation{Department of Physics, Korea Advanced Institute of Science and Technology, Daejeon 34141, Republic of Korea}

\date{\today}

\begin{abstract}
    We investigate how rapidly two-dimensional brickwork circuits composed of independent Haar-random two-qubit gates reproduce the second moments of the Haar measure. 
{We prove that the optimal depth required to form a relative-error
$\epsilon_{\mathrm{des}}$-approximate unitary $2$-design on an $n$-qubit square lattice
is $\Theta(\log(n/\epsilon_{\mathrm{des}}))$.}
{This also establishes the optimal anticoncentration depth of $\Theta(\log n)$, resolving an open problem for two-dimensional brickwork circuits.}
{Our upper bound extends to a broad class of interaction graphs with
polynomial growth, including lattices in any fixed spatial dimension.
Our matching lower bound holds even for the expected circuit depth under
arbitrary connectivity and arbitrary distributions over pairing schedules.
Finally, we show that even circuit ensembles with identical single-layer
distributions can exhibit substantially different design depths.
At fixed accuracy, applying the four brickwork layers in a uniformly random
order within each block suffices for logarithmic depth, whereas sampling
them independently requires at least linear depth.}
\end{abstract}

\maketitle

\addtocontents{toc}{\protect\iffalse}

\section{Introduction}\label{section:intro}
\begin{figure*}[t]
    \centering
    \includegraphics[
        width=\textwidth,
        trim={23bp 637.7bp 92.5bp 20.2bp},
        clip
    ]{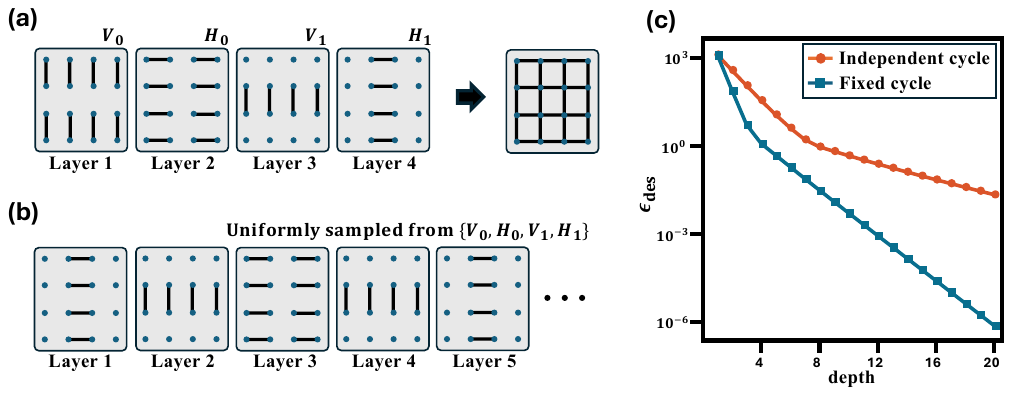}
    \caption{
    Two-dimensional examples of brickwork layer schedules.
    In each layer, all two-qubit gates are drawn independently
    from the Haar measure on $\mathbb{U}(4)$.
    (a) Fixed cycle. The four matchings are applied in a
    prescribed order and repeated periodically.
    (b) Independent cycle. Each layer is sampled independently
    and uniformly from the four matchings.
    (c) Relative design error $\epsilon_{\mathrm{des}}$ as a
    function of circuit depth on a $4\times4$ square lattice
    with periodic boundary conditions.
    The blue and orange curves correspond to the fixed cycle
    and independent cycle, respectively.
    }
    \label{fig1}
\end{figure*}

{Random unitaries play a central role in quantum information
science~\cite{elben2019statistical} and quantum many-body physics~\cite{nahum2018operator}.
Although generating a Haar-random unitary requires resources
exponential in the system size~\cite{schuster2025random}, many of its physically
relevant statistical properties can be reproduced by much simpler
quantum dynamics.}

{Local random quantum circuits provide a minimal model of
chaotic quantum many-body dynamics~\cite{nahum2018operator,vonkeyserlingk2018operator,fisher2023random}.
A central question in this setting is how rapidly global randomness
emerges from local interactions and how this timescale depends on the
underlying spatial geometry. Brickwork circuits, in which independently
sampled two-qubit gates act in parallel on alternating sets of disjoint
neighboring pairs, provide a simple and experimentally relevant setting
for addressing this question~\cite{arute2019quantum,gao2025establishing}.}

{To quantify this emergence of global randomness, we use
the framework of approximate unitary designs, which characterize
convergence to the Haar measure in terms of moments~\cite{dankert2009exact,brandao2016local}.}
{For circuits of independent Haar-random
two-qubit gates in which every qubit participates
at least once, the first moment agrees exactly
with its Haar value.
The second moment is therefore the first
nontrivial one and already captures a wide
range of physically relevant quantities.}
{Unitary $2$-designs reproduce this moment exactly.
Their approximate counterparts are widely used in} quantum state and process characterization~\cite{dankert2009exact,derbyshire2020randomized,ohliger2013efficient},
quantum communication~\cite{szehr2013decoupling,hirche2014efficient},
and randomized measurements of entanglement and topological
properties in quantum many-body systems~\cite{elben2018renyi,vermersch2018unitary,cian2021many,bringewatt2024randomized}.
{They also help explain the trainability of variational quantum circuits}~\cite{holmes2022connecting}.

Throughout this work, we focus on relative-error approximate
unitary $2$-designs, which provide multiplicative guarantees
on the outcome probabilities of arbitrary two-copy experiments.
For an ensemble $\mathcal{E}$ of $n$-qubit unitaries, define
its second-moment channel as
\begin{equation}
    \Phi_{\mathcal{E}}(X):=
    \mathbb{E}_{U\sim\mathcal{E}}
    \left[U^{\otimes 2}X(U^\dagger)^{\otimes 2}\right].
\end{equation}
An ensemble $\mathcal{E}$ forms a relative-error
$\epsilon_{\mathrm{des}}$-approximate unitary $2$-design~\cite{brandao2016local} if
\begin{equation}\label{eq:intro-design}
    (1-\epsilon_{\mathrm{des}})\Phi_{\mathrm H}
    \preceq_{\mathrm{CP}}
    \Phi_{\mathcal{E}}
    \preceq_{\mathrm{CP}}
    (1+\epsilon_{\mathrm{des}})\Phi_{\mathrm H},
\end{equation}
where $\Phi_{\mathrm H}$ denotes the Haar second-moment
channel on $\mathrm{U}(2^n)$, and
$\Phi_1\preceq_{\mathrm{CP}}\Phi_2$ means that
$\Phi_2-\Phi_1$ is completely positive.

{Structured constructions based on overlapping patches of random
unitaries can achieve approximate unitary designs in logarithmic
depth~\cite{schuster2025random}. 
While these constructions show how efficiently such designs can be
engineered, a distinct physical question is how rapidly they emerge
from local random dynamics. This motivates the study of unstructured random circuits,
in which each two-qubit gate is drawn independently from the Haar
measure~\cite{brandao2016local,harrow2023approximate}.}
{Recently, Li established optimal convergence bounds for such circuits
in both one-dimensional brickwork and all-to-all
architectures~\cite{li2026unstructured}. In particular, one-dimensional brickwork
circuits form relative-error $\epsilon_{\mathrm{des}}$-approximate unitary
$2$-designs in depth $\Theta(\log(n/\epsilon_{\mathrm{des}}))$.}

{Beyond one dimension, however, the optimal design depth
for local random circuits remains less well understood.
Higher-dimensional geometries arise naturally in quantum many-body
physics and in random circuit sampling (RCS) experiments on
two-dimensional superconducting processors~\cite{arute2019quantum,gao2025establishing}.
In RCS, an important signature of global randomness is the
anticoncentration of the ideal output distribution, which plays a key role in both
hardness arguments~\cite{bouland2019complexity} and efficient classical
simulation of noisy circuits~\cite{Aharonov2023,go2026noisy}.
Dalzell et al.~\cite{dalzell2022random} established logarithmic-depth
anticoncentration in one dimension and conjectured the same scaling
for higher-dimensional lattices.
Since relative-error approximate unitary $2$-designs guarantee
anticoncentration~\cite{hangleiter2018anticoncentration,bouland2019complexity}, a stronger
question is whether logarithmic depth suffices for design formation
under higher-dimensional local random dynamics.}

{One can readily construct logarithmic-depth designs on
higher-dimensional lattices by embedding a one-dimensional brickwork
circuit. Such an embedding, however, effectively reduces the dynamics
to one dimension, leaving open how rapidly designs emerge when local
interactions extend along all spatial directions.
Although increased connectivity is expected to facilitate convergence,
such an extension is nontrivial, since inserting additional random
gates can increase the design error~\cite{belkin2025absence}.}

{In this work, we resolve both questions for two-dimensional
brickwork circuits. While we focus on this experimentally relevant setting,
our analysis applies to a broader class of interaction geometries and layer
schedules.}

\begin{theorem*}[Informal]
\label{thm:brickwork}
    The optimal depth for two-dimensional brickwork circuits
    with independent Haar-random two-qubit gates to form a
    relative-error $\epsilon_{\mathrm{des}}$-approximate unitary $2$-design is
    \begin{equation}
    \label{eq:intro-depth}
        d_{\mathrm{BW}}(n,\epsilon_{\mathrm{des}})
        =\Theta\!\left(\log\frac{n}{\epsilon_{\mathrm{des}}}\right).
    \end{equation}
\end{theorem*}

{We also establish the optimal
anticoncentration depth of $\Theta(\log n)$, confirming the conjecture
of Dalzell et al.~\cite{dalzell2022random} for this architecture.}

Our lower bound establishes the asymptotic optimality of
brickwork circuits among circuits composed of independent
Haar-random two-qubit gates, even with all-to-all connectivity
and arbitrary pairings.
{It extends the fixed-accuracy lower bound of Dalzell et al.~\cite{dalzell2022random}
to account for the design error $\epsilon_{\mathrm{des}}$,
recovering the scaling discussed by Belkin et al.~\cite{belkin2025apparent}.}
{Moreover, our lower bound holds even for the expected
circuit depth, allowing the depth to vary across realizations.}

{This establishes a separation between unstructured and
structured circuits in two dimensions, where the latter can achieve
depth $O(\sqrt{\log n})$ at fixed accuracy without ancillas~\cite{du2026low}.}

{Finally, we show that the layer schedule matters even when
both the interaction geometry and the single-layer distribution are fixed.
Applying the four matchings in a uniformly random order within each
block of four layers suffices for logarithmic design depth at fixed
accuracy. Sampling each layer independently and uniformly from the
same four matchings instead requires at least linear depth in $n$.}

\section{Results}

{The convergence of local random quantum circuits to Haar randomness
has been studied through Markov-chain representations~\cite{dalzell2022random,li2026unstructured},
transfer matrices~\cite{belkin2024approximate,belkin2025apparent},
and mappings to classical statistical mechanics~\cite{hunterjones2019unitary}.}
A widely used approach is to bound the spectral gap of the
associated moment operator~\cite{brandao2016local,belkin2024approximate}.
Recently, Baer and Haah established a constant spectral gap for
one-dimensional brickwork circuits, independent of both the
system size and the design order~\cite{baer2026random}.
However, the standard conversion from a spectral-gap bound to a
bound on the design error introduces a prefactor exponential in
$n$. Even with a constant gap, this yields only a linear-depth
upper bound at fixed design order and accuracy.

To overcome this limitation, we develop a transfer-matrix approach
that exploits the geometric structure of the interaction graph
to bound the convergence of the second-moment channel.
For the upper bound, we characterize the evolution of partial
swap operators $F_S$, which exchange the two copies of the
system only on a subset $S$ of qubits.
The key observation is that the contraction of each swap
configuration can be controlled through the size and spatial
distribution of its boundary.

For the lower bound, we consider the collision
probability, namely, the probability that two
independent samples drawn from the same circuit
output distribution coincide~\cite{dalzell2022random}.
For a unitary ensemble $\mathcal E$, we define
the mean collision probability as
\begin{equation}
\label{eq:main-collision}
    Z:=
    \mathbb E_{\psi}
    \mathbb E_{U\sim\mathcal E}
    \left[
        \sum_{x\in\{0,1\}^n}
        |\bra{x}U\ket{\psi}|^4
    \right],
\end{equation}
where $\ket{\psi}$ is a random product state
whose single-qubit components are drawn
independently from the Haar measure.
For a Haar-random unitary, the corresponding
mean collision probability is
$Z_{\mathrm H}=2/(2^n+1)$.
Since a relative-error approximate unitary $2$-design
must reproduce this quantity to within the prescribed relative error,
its convergence provides a lower bound on the design depth.
{This quantity also allows us to characterize anticoncentration.}

\subsection{Upper bound}
\label{sec:upper-bound}

Consider an $n$-qubit random circuit on a square lattice
$G=(V,E)$, where $V$ denotes the set of qubits and $E$ the
set of nearest-neighbor bonds. Each layer consists of independent
Haar-random two-qubit gates acting on disjoint pairs of
neighboring qubits.

As illustrated in Fig.~\ref{fig1}(a), the standard two-dimensional
brickwork architecture cycles through four matchings corresponding
to the even and odd bonds along the horizontal and vertical directions.
We establish the following upper bound.

\begin{theorem}[Upper bound]
\label{thm:upper-bound}
    Consider a depth-$d$ brickwork circuit on
    an $n$-qubit two-dimensional square lattice with independent
    Haar-random two-qubit gates.
    Suppose that each complete block of four
    layers covers all nearest-neighbor bonds.
    Then, there exists a universal constant $C>0$
    such that the circuit forms a relative-error
    $\epsilon_{\mathrm{des}}$-approximate unitary $2$-design
    for $0<\epsilon_{\mathrm{des}}<1$ whenever
    \begin{equation}
        d\geq C\log\frac{n}{\epsilon_{\mathrm{des}}}.
    \end{equation}
\end{theorem}

Theorem~\ref{thm:upper-bound} allows the four matchings to be applied
in an arbitrary order that may vary between blocks.
More generally, the same logarithmic-depth scaling
holds whenever each block of a constant number of layers covers
all edges of a fixed connected interaction graph with uniform
polynomial growth, meaning that the number of vertices within
graph distance $r$ of any vertex is bounded by a polynomial in $r$
independent of the vertex and the system size. This includes hypercubic lattices in any fixed spatial
dimension (see Appendix~\ref{app:upper-generalization}).

Our proof exploits both conditions to bound the relative
design error. Covering every edge ensures contraction within
each block. To account for the contraction accumulated over
earlier blocks, we trace the dynamics backward from each edge
and use polynomial growth to limit the number of edges that
can influence it.
Let $X_d$ denote an upper bound on the relative design error
at depth $d$. Since our initial bound $X_0$ grows exponentially
with $n$, reducing $X_d$ by a constant factor per block of
$r$ layers, i.e., $X_{d+r}\sim cX_d$ with $0<c<1$, would
yield only an $O(n)$ upper bound on the depth.
The advantage of accounting for the contraction accumulated
over earlier blocks becomes apparent when $X_d$ is large.
In this regime, our bound takes the form
\begin{equation*}
    X_{d+r}\sim X_d^{1-\gamma},
\end{equation*}
where $\gamma\in(0,1)$ is a constant independent of $n$ and $d$.
This reduces $\log X_d$ by a constant fraction per block,
yielding an $O(\log n)$ upper bound at fixed accuracy.
The complete proof is provided in Appendix~\ref{app:upper-bound}.

{We say that the circuit ensemble anticoncentrates when
$Z\leq 2Z_{\mathrm H}$, where $Z$ is defined in Eq.~\eqref{eq:main-collision}.
Combining Theorem~\ref{thm:upper-bound} at fixed accuracy with the
general lower bound on anticoncentration~\cite{dalzell2022random},
we obtain the following corollary.}

\begin{corollary}[Anticoncentration]
\label{cor:anticoncentration}
    The optimal depth for two-dimensional
    brickwork circuits to achieve
    anticoncentration is
    \begin{equation}
        d_{\mathrm{AC}}(n)=\Theta(\log n).
    \end{equation}
\end{corollary}

This resolves the conjecture on the
anticoncentration depth of random quantum
circuits~\cite{dalzell2022random} for
two-dimensional brickwork architectures.
{Appendix~\ref{app:uniform-matchings} gives a separate proof of logarithmic-depth anticoncentration for circuits with an independently and uniformly sampled perfect matching of all qubits in each layer.}


\subsection{Role of the layer schedule}

Theorem~\ref{thm:upper-bound} and its generalization allow
considerable flexibility in both the interaction geometry and
the ordering of layers. However, they share a common requirement
that every edge be activated within each block of a constant
number of layers. Would logarithmic depth still suffice if each layer
were sampled independently and uniformly from
the same set of matchings?

To address this question, we consider the four matchings
shown in Fig.~\ref{fig1}(a) and compare two ensembles of
two-dimensional brickwork circuits with identical single-layer
distributions but different layer schedules.
In the first ensemble, the four matchings are applied in a
uniformly random order within each block of four layers.
Every block therefore covers all nearest-neighbor bonds, and
Theorem~\ref{thm:upper-bound} applies.
In the second ensemble, each layer is sampled independently
and uniformly from the same four matchings, as illustrated
in Fig.~\ref{fig1}(b).
In both ensembles, each bond is activated with probability
$1/4$ in every layer, yet their design depths differ substantially.

We show that independent sampling requires a depth of
\begin{equation}
    d=\Omega(n)
\end{equation}
to form a relative-error approximate unitary $2$-design,
even at fixed accuracy (see Appendix~\ref{app:independent-sampling}).
The underlying reason is that independent sampling allows
one matching to be selected throughout the circuit.
At logarithmic depth, the probability of this event decreases
only polynomially with $n$, whereas the corresponding mean
collision probability is exponentially larger than its Haar value.
Consequently, these rare schedules can dominate the
ensemble-averaged collision probability.

Thus, changing the layer schedule alone can increase the required
design depth from logarithmic to at least linear in the system size,
even with identical hardware connectivity, gate distributions,
and single-layer statistics.

{For the numerical illustration in Fig.~\ref{fig1}(c), we use
the fixed cycle in Fig.~\ref{fig1}(a) in place of the random
permutation within each block. On a $4\times4$ square lattice,
the relative design error decreases substantially faster for this
fixed cycle than for independent sampling [Fig.~\ref{fig1}(b)].}

\subsection{Lower bound}
\label{sec:lower-bound}

\begin{table*}[t]
    \centering
    \renewcommand{\arraystretch}{1.2}
    \begin{tabular*}{\textwidth}{@{\extracolsep{\fill}}cccc@{}}
    \hline
    Reference
    & Depth lower bound
    & Connectivity
    & Pairing rule
    \\
    \hline
    \cite{dalzell2022random,fefferman2024anti}
    & $\Omega(\log(n/\epsilon_{\mathrm{des}}))$
    & Arbitrary
    & Fixed
    \\
    \cite[$2$-design]{li2026unstructured}
    & $\Omega(\log(n/\epsilon_{\mathrm{des}}))$
    & 1D 
    & Alternating layers
    \\
    \cite[$2$-design]{li2026unstructured}
    & $\Omega(\log(n/\epsilon_{\mathrm{des}}))$
    & All-to-all
    & Uniform random sampling
    \\
    \hline
    This work
    & $\mathbb E[d]=\Omega(\log(n/\epsilon_{\mathrm{des}}))$
    & Arbitrary
    & Arbitrary
    \\
    \hline
    \end{tabular*}
    \caption{
    Depth lower bounds for relative-error approximate
    unitary $2$-designs with independent Haar-random
    two-qubit gates.
    Connectivity specifies which qubits can interact,
    while the pairing rule specifies how the interacting
    pairs are chosen. A fixed pairing rule means that the sequence of
    interacting pairs is predetermined and remains
    the same across all circuit realizations.
    An arbitrary pairing rule allows any distribution
    over sequences of interacting pairs, including
    deterministic sequences and sequences of varying lengths.
    Our lower bound applies to the expected circuit depth and consequently also to the worst-case depth.
    The first row combines the lower bounds on
    the system size dependence~\cite{dalzell2022random}
    and the error dependence~\cite{fefferman2024anti}.
    In the third row, uniform random sampling means
    that each interacting pair is chosen independently
    and uniformly from all $\binom{n}{2}$ possible pairs.
    The depth lower bound follows from the gate count
    lower bound since each layer contains at most
    $n/2$ gates.
    }
    \label{tab:lower-bound}
\end{table*}

%
%

{
While the preceding example shows that the choice of layer schedule
can substantially slow down design formation, can a suitable choice
of schedule or interaction geometry accelerate it beyond logarithmic
depth? We show that logarithmic depth is optimal even with unrestricted
connectivity and arbitrary distributions over pairing schedules.

Previous studies have established an $\Omega(\log n)$
depth lower bound for anticoncentration in general
circuit architectures~\cite{dalzell2022random} and
investigated the dependence of the design depth on
the approximation error~\cite{fefferman2024anti,belkin2025apparent}.
Table~\ref{tab:lower-bound} compares the depth lower
bounds for different pairing rules.

Our approach yields a quantitative lower bound on the excess collision
probability above its Haar value, uniformly over all pairing schedules.
This leads to a lower bound on the expected circuit depth, even for
ensembles of circuits with varying depths.
\par}

\begin{theorem}[Lower bound]
\label{thm:lower-bound}
    Consider an ensemble of ancilla-free quantum
    circuits on $n\geq3$ qubits composed of two-qubit
    gates, with an arbitrary distribution over
    pairing schedules of possibly varying depths.
    Conditional on the schedule, each gate is drawn
    independently from the Haar measure on
    $\mathrm{U}(4)$.
    If the ensemble forms a relative-error
    $\epsilon_{\mathrm{des}}$-approximate unitary $2$-design
    for $0<\epsilon_{\mathrm{des}}<1$, its expected
    circuit depth satisfies
    \begin{equation}
    \label{eq:lower-depth}
        \mathbb E[d]
        =\Omega\!\left(
        \log\frac{n}{\epsilon_{\mathrm{des}}}
        \right).
    \end{equation}
\end{theorem}

Our proof builds on the probabilistic
representation of the collision probability
developed in Ref.~\cite{dalzell2022random}.
For the mean collision probability $Z$
defined in Eq.~\eqref{eq:main-collision},
the relative-error design condition
in Eq.~\eqref{eq:intro-design} implies
\begin{equation}
\label{eq:collision-design}
    \frac{Z}{Z_{\mathrm H}}-1\leq\epsilon_{\mathrm{des}}.
\end{equation}


{
The key observation is that the relative excess $Z/Z_{\mathrm H}-1$
is bounded below by a constant times the sum of the excess
single-qubit purities above their Haar values.
Starting from a random product state, the mean purity of
each qubit approaches its Haar value at most exponentially
fast in the circuit depth.
Reducing even one such deviation to
$O(\epsilon_{\mathrm{des}})$ therefore requires depth
$\Omega(\log(1/\epsilon_{\mathrm{des}}))$.

Summing these nonnegative contributions over all $n$ qubits
introduces an additional $\log n$ term in the depth lower bound.
For each fixed pairing schedule of depth $d$, we obtain
a lower bound of $(n/18)5^{-d}$ on $Z/Z_{\mathrm H}-1$
(see Appendix~\ref{app:lower-bound}).
Since $5^{-d}$ is convex in $d$, averaging over pairing
schedules and applying Jensen's inequality gives
\begin{equation}
\label{eq:main-excess-depth}
\begin{aligned}
    \frac{Z}{Z_{\mathrm H}}-1
    &\geq
    \frac{n}{18}\mathbb E\!\left[5^{-d}\right]
    \\
    &\geq
    \frac{n}{18}5^{-\mathbb E[d]}.
\end{aligned}
\end{equation}
Combining Eqs.~\eqref{eq:collision-design}
and~\eqref{eq:main-excess-depth} yields
Theorem~\ref{thm:lower-bound}.
\par}

Combining Theorems~\ref{thm:upper-bound}
and~\ref{thm:lower-bound}, we obtain the
optimal design depth
\begin{equation}
    d_{\mathrm{BW}}(n,\epsilon_{\mathrm{des}})
    =\Theta\!\left(\log\frac{n}{\epsilon_{\mathrm{des}}}\right).
\end{equation}
%

{
Even with unrestricted connectivity and arbitrary pairing schedules,
independent Haar-random two-qubit gates require logarithmic depth at
fixed accuracy. In contrast, structured constructions can achieve depth
$O(\sqrt{\log n})$ in two dimensions without ancillas~\cite{du2026low}.
\par}

{Thus, approximate unitary designs can be engineered at depths
below the timescale on which they emerge from independent
local random gates.}

\section{Discussion}
\label{sec:discussion}

{Our results show that local random dynamics can reproduce
the second moments of the Haar measure in logarithmic depth across a
broad range of interaction geometries. For independent Haar-random
two-qubit gates, the optimal depth of $\Theta(\log(n/\epsilon_{\mathrm{des}}))$
is achieved on any connected interaction graph with uniform polynomial
growth, provided that every block of $O(1)$ layers covers all edges.
For two-dimensional brickwork circuits, this also establishes the optimal
anticoncentration depth of $\Theta(\log n)$. Neither increasing the spatial
dimension nor allowing all-to-all connectivity or fluctuating circuit
depths can asymptotically improve the design depth, even in expectation.
Yet, as our results on layer schedules demonstrate, how the available
connectivity is exploited can fundamentally alter the timescale for
design formation.} 

These findings suggest several directions for future research.
Whether higher spatial dimensions nevertheless offer
an advantage may depend on how randomness is used
in a given task.
Approximate unitary $2$-designs aim to reproduce
Haar-averaged outcome probabilities uniformly over
all experiments with two parallel black-box uses
of the same unitary.
In many applications, however, a classical description
of the sampled unitary is available and can be explicitly
exploited by the algorithm.
Indeed, recent work on quantum state learning has shown
that certain performance guarantees can be achieved
without satisfying the corresponding approximate
unitary design condition~\cite{cho2026quantum}.
Our lower bound on design depth therefore need not
extend to individual tasks.
An interesting open question is which tasks can match
the performance of Haar-random unitaries at sublogarithmic
brickwork depth and whether increasing the spatial
dimension can further reduce this depth.

Another direction concerns the choice of local gates.
Since our analysis depends only on second moments,
both bounds extend to independent two-qubit gates
drawn from exact unitary $2$-designs.
A practically relevant question is whether the
logarithmic design depth persists for ensembles
consisting of native entangling gates interleaved
with random single-qubit rotations.
Understanding which properties of these gates govern
the convergence to Haar randomness could help identify
efficient implementations of unitary designs on
existing quantum hardware.

\section*{DATA AVAILABILITY}
The code and data used to generate Fig.~\ref{fig1}(c) are available at \url{https://github.com/gyungmincho/unitary-2-designs-fig1c}.

\section*{ACKNOWLEDGEMENTS}
{
G.C. and C.O. acknowledge support from the Ministry of Science and ICT (MSIT), Republic of Korea, through the National Research Foundation of Korea (NRF) under Grants No.~RS-2024-00431768 and No.~RS-2025-00515456 and the Institute of Information \& Communications Technology Planning \& Evaluation (IITP) under Grants No.~IITP-2025-RS-2025-02283189, No.~IITP-2025-RS-2025-02263264, and No.~IITP-2025-RS-2025-25464990. Y.L. acknowledges support from the Institute of Information \& Communications Technology Planning \& Evaluation (IITP) under Grants No.~IITP-2024-RS-2024-00437284.

The authors used generative AI tools, including GPT-6.3 Astra (OpenAI) and Claude Fable 5.2 (Anthropic), throughout this work to explore ideas, develop and check mathematical arguments, and prepare the manuscript. The authors take full responsibility for the content of this work.
}

\bibliography{main_ref}

\clearpage
\appendix
\onecolumngrid

\tableofcontents
\addtocontents{toc}{\protect\fi}

\section{Related work}
\label{sec:related-work}
\subsection{Approximate unitary designs}

How shallow can a quantum circuit be while reproducing
the statistical properties of Haar-random unitaries?
The answer depends on which properties we wish to reproduce
and how much freedom we have in designing the circuit.
Unitary designs specify which moments of the Haar measure
a circuit ensemble reproduces~\cite{dankert2009exact,brandao2016local}.
For example, suppose we prepare the same input state twice,
apply the same circuit to each copy, and measure both in
the computational basis. How often do the outcomes agree?
A unitary $2$-design reproduces the Haar average
of this collision probability. Since this average is
exponentially small in the number of qubits, even a small
additive error can obscure it. 
{A relative-error guarantee controls the error on the scale
of the probability itself. By contrast, a bound on the diamond
norm distance between moment channels gives an additive guarantee
on outcome probabilities. Table~\ref{tab:upper-comparison} distinguishes
these criteria when comparing depth bounds.}
One approach to constructing shallow designs is to apply
random unitaries to overlapping patches of qubits.
At fixed design order and accuracy, this approach achieves
logarithmic depth even on a one-dimensional
chain~\cite{schuster2025random}.
In two dimensions, structured circuits can achieve a depth
of $O(\sqrt{\log n})$ without ancillary qubits~\cite{du2026low}.
These constructions exploit the freedom to organize gates
within each patch. In a standard random brickwork circuit,
every two-qubit gate is drawn independently from the Haar
measure, and the pattern of interacting pairs is prescribed.

\subsection{{Design formation in local random circuits}}

\begin{table*}[t]
\centering

\renewcommand{\arraystretch}{1.15}
\begin{tabular*}{\textwidth}{@{\extracolsep{\fill}}llccc@{}}
\hline
Reference & Architecture & Order & Error & Depth \\
\hline
\multicolumn{5}{l}{\textit{Structured constructions}} \\
Schuster et al.~\cite{schuster2025random} & 1D overlapping patches & $k$ & Relative & $O(\log n)$ \\
Du et al.~\cite{du2026low} & 2D, ancilla-free & $k$ & Relative & $O(\sqrt{\log n})$ \\
\hline
\multicolumn{5}{l}{\textit{Local circuits with independent Haar gates}} \\
Brand\~ao et al.~\cite{brandao2016local} & 1D random layer selection & $k$ & Relative & $O(n)$ \\
Harrow and Mehraban~\cite{harrow2023approximate} & 2D row and column circuits & $k$ & Diamond & $O(\sqrt n)$ \\
Belkin et al.~\cite{belkin2024approximate} & Bounded connection depth & $2$ & Diamond & $O(n)$ \\
Baer and Haah~\cite{baer2026random} & 1D brickwork & $k$ & Relative & $O(n)$ \\
Laracuente~\cite{laracuente2025shallow} & 1D brickwork & $k$ & Diamond & $O(5^{\log^* n}\log n)$ \\
Li~\cite{li2026unstructured} & 1D brickwork & $k$ & Relative & $O(\log n)$ \\
Thabet et al.~\cite{thabet2026brickwork} & 1D brickwork & $2$ & Relative & $O(\log n)$ \\
\textbf{This work} & \textbf{2D brickwork} & $2$ & Relative & $O(\log n)$ \\
\hline
\end{tabular*}
\caption{{Selected depth upper bounds for approximate unitary designs
at fixed accuracy and fixed local dimension. Here $k$ denotes any fixed
order $k\geq 2$. Relative and Diamond denote relative error in the
completely positive order and additive error in diamond norm, respectively.
We list the cases relevant to our comparison. Our qubit result also
extends to connected graphs with uniform polynomial growth under the
block coverage condition of Appendix~\ref{app:upper-generalization}.}}
\label{tab:upper-comparison}
\end{table*}

{
On a chain, the same two nearest-neighbor matchings give rise to
different circuit ensembles depending on how the layers are scheduled.
In the parallel model of Brand\~ao et al.~\cite{brandao2016local}, each
layer is chosen independently and uniformly from the even and odd
matchings. They proved a linear-depth upper bound at fixed design
order and accuracy. Standard 1D brickwork instead alternates between
the two matchings, covering every bond in two layers.

For this alternating schedule, numerical evidence suggested logarithmic
depth for relative-error unitary $2$-designs~\cite{belkin2025apparent}.
Baer and Haah~\cite{baer2026random} proved a spectral gap independent of
system size and design order for 1D brickwork circuits, later computed
exactly for open chains
by Dong and Fan~\cite{dong2026spectral}. The standard conversion to
relative error gives a depth bound of $O(nk+\log(1/\epsilon_{\mathrm{des}}))$.
For additive error in diamond norm, Laracuente~\cite{laracuente2025shallow}
obtained nearly logarithmic depth at fixed order and accuracy.
Li~\cite{li2026unstructured} proved optimal depth
$\Theta(\log(n/\epsilon_{\mathrm{des}}))$ for every fixed order $k\geq 2$ on a chain
of qubits. Thabet et al.~\cite{thabet2026brickwork} also established
an $O(\log(n/\epsilon_{\mathrm{des}}))$ upper bound for order two on open chains
of an even number of qudits of fixed local dimension.

In two dimensions, Harrow and Mehraban~\cite{harrow2023approximate}
run 1D circuits in parallel along all rows before switching to the
columns. At fixed order and accuracy, each such stage has depth
$O(\sqrt n)$ and a constant number of stages suffices in diamond norm.
Belkin et al.~\cite{belkin2024approximate} derived bounds for more
general architectures in terms of how frequently the gates form a
connected interaction graph. For the square-lattice brickwork schedule,
their analysis gives an $O(n)$ depth bound at order two and fixed
diamond-norm error. In this schedule, both lattice directions are
used within every four-layer block. We exploit this repeated coverage
to obtain logarithmic depth with relative error.
\par}

\subsection{{Anticoncentration and unitary 2-designs}}

{
Anticoncentration quantifies how broadly a circuit's output
probabilities are spread over computational basis states.
For a given output distribution $p$, the collision probability
$\sum_x p(x)^2$ is the inverse participation ratio in this basis.
Its reciprocal gives an effective number of populated basis states,
equal to $M$ for a distribution uniform on $M$ strings.
Thus, the condition $Z\leq 2Z_{\mathrm H}$ on the mean collision
probability in Eq.~\eqref{eq:main-collision} guarantees that the
mean effective number of populated states is at least
$1/Z\geq (2^n+1)/4$ by Jensen's inequality. This gives a measure
of how far the output has spread in random circuit sampling
without requiring the distribution to be uniform.

In standard hardness arguments for approximate random circuit sampling,
a small additive error in an output probability can still correspond
to a large relative error if the probability is too small.
Anticoncentration ensures that a constant fraction of output
probabilities are large enough for the additive estimates obtained
in these arguments to yield meaningful relative estimates~\cite{hangleiter2018anticoncentration}.
The argument also requires a suitable average-case hardness assumption
for estimating these probabilities~\cite{bouland2019complexity}.

{Anticoncentration also plays an important role in the classical simulation of noisy random circuits. Aharonov et al.~\cite{Aharonov2023} used anticoncentration of the ideal circuit ensemble to control the truncation error in a Pauli-path expansion, obtaining a polynomial-time classical sampling algorithm under constant-rate depolarizing noise. In particular, the depth-dependent collision probability bound obtained in this work is used in our companion paper~\cite{go2026noisy} to establish efficient classical sampling under more general single-qubit noise, even in regimes where the noisy output distribution itself fails to anticoncentrate.}

The collision probability probes a single two-copy measurement,
namely whether the two outcomes agree. A relative-error approximate
unitary $2$-design controls all such experiments, including those
with inputs entangled with a reference system. In particular,
Eq.~\eqref{eq:intro-design} implies
\begin{equation*}
    (1-\epsilon_{\mathrm{des}})Z_{\mathrm H}
    \leq Z \leq
    (1+\epsilon_{\mathrm{des}})Z_{\mathrm H}.
\end{equation*}
A partial converse holds for output states. For local random
circuits satisfying the local-unitary invariance assumptions of
Ref.~\cite{heinrich2026anticoncentration}, Heinrich et al. showed
that $Z\leq(1+\delta)Z_{\mathrm H}$ implies a relative-error
$O(\delta)$-approximate \emph{state} $2$-design for a fixed product
input. Local input invariance makes this choice equivalent to
averaging over product inputs as in Eq.~\eqref{eq:main-collision}.
This conclusion concerns the output state ensemble and does not
by itself establish a unitary $2$-design.

Dalzell et al.~\cite{dalzell2022random} established logarithmic
anticoncentration depth on a one-dimensional ring and conjectured
the same scaling for higher-dimensional lattices. Our upper bound
confirms this prediction for square-lattice brickwork circuits.
For general architectures, Dalzell et al. also proved that
anticoncentration requires depth $\Omega(\log n)$.
For parallel architectures in which every qubit participates in each layer,
Deshpande et al.~\cite{deshpande2022tight} ruled out sublogarithmic
depth even under the weaker requirement that a fixed output string
have probability at least $\alpha 2^{-n}$ with constant probability
over the circuit ensemble, for some constant $\alpha>0$.

The collision probability also gives a lower
bound on the expected design depth.
Combining the upper inequality above with
Eq.~\eqref{eq:main-excess-depth} shows that
\begin{equation*}
    \frac{n}{18}5^{-\mathbb E[d]}
    \leq\epsilon_{\mathrm{des}}.
\end{equation*}
Thus, the logarithmic depth requirement persists
even when the circuit depth varies across
realizations.

While anticoncentration requires the mean collision probability to lie
within a constant factor of its Haar value, an approximate unitary
$2$-design requires agreement to within a prescribed relative error
$\epsilon_{\mathrm{des}}$. This distinction becomes apparent when
comparing the following two lower bounds for circuits of depth at most
$d$ with independent Haar-random two-qubit gates.
Using at most $nd/2$ gates in Eq.~\eqref{eq:previous-collision-bound}
gives the first bound below, while Eq.~\eqref{eq:main-excess-depth}
gives the second.
\begin{align*}
  \frac{Z}{Z_{\mathrm H}} &\geq \frac12
  \exp\!\left(\frac{\log 2}{3}n5^{-d}\right)
  &&\text{(Dalzell et al.)},\\
  \frac{Z}{Z_{\mathrm H}} &\geq 1+\frac{n}{18}\,5^{-d}
  &&\text{(this work)}.
\end{align*}
The first bound is stronger for large $n5^{-d}$, but falls below
unity as $n5^{-d}$ tends to zero. The second bounds the excess
above unity even in this regime.
\par}

\section{Preliminaries}
\label{sec:preliminaries}

We write $V=[n]$ for the set of qubits and $N=2^n$ for
the Hilbert-space dimension.
Throughout this section, we condition on the pairing
schedule, under which all two-qubit gates are drawn
independently from the Haar measure on $\mathrm{U}(4)$.
All logarithms are natural.

\subsection{Graph representation}

We represent the interaction geometry of an $n$-qubit
circuit by a simple undirected graph $G=(V,E)$, where
$V=[n]$ denotes the set of qubits and each edge
$e=\{i,j\}\in E$ represents an interaction between
qubits $i$ and $j$.
We denote the degree of a vertex $i\in V$ and the
maximum degree of $G$ by
\begin{equation}
\label{eq:pre-degree}
    \deg_G(i)
    :=
    |\{e\in E:i\in e\}|,
    \qquad
    \texttt{deg}(G)
    :=
    \max_{i\in V}\deg_G(i).
\end{equation}

Each layer of the circuit corresponds to a matching
$M\subseteq E$, namely, a set of edges with no common
vertices.
The interaction graph of a block is obtained by taking
the union of the matchings associated with its layers.
Since each qubit participates in at most one two-qubit
gate per layer, the maximum degree of the interaction
graph is bounded by the number of layers in the block.

\begin{definition}[Boundary and incident vertices]
\label{def:pre-boundary}
For an edge subset $J\subseteq E$, let $V_J$ denote
the set of vertices incident to at least one edge in
$J$.
For a vertex subset $S\subseteq V$, let $\partial S$
denote the set of edges connecting $S$ and its
complement $S^c:=V\setminus S$.
Explicitly,
\begin{equation}
\label{eq:pre-boundary}
    V_J:=\bigcup_{e\in J}e,
    \qquad
    \partial S
    :=
    \{e\in E:|e\cap S|=1\}.
\end{equation}
\end{definition}

By definition, $|V_J|\leq2|J|$.
Moreover, $\partial S=\partial S^c$, and if $G$ is
connected, then $\partial S=\emptyset$ if and only if
$S\in\{\emptyset,V\}$.

We associate each subset $S\subseteq V$ with its
indicator vector $w(S)\in\{0,1\}^n$, defined by
\begin{equation}
    w(S)_i:=\mathrm{1}_{\{i\in S\}}.
\end{equation}
For $C\subseteq V$, we write
$w(S)_C:=(w(S)_i)_{i\in C}$ for its restriction to $C$.
With this notation, an edge $e=\{i,j\}$ belongs to
$\partial S$ if and only if $w(S)_i\neq w(S)_j$.

We denote the graph distance between two vertices
$i,j\in V$ by $d(i,j)$.
For a vertex $i\in V$ and edges $e_1,e_2\in E$, we define
$d(i,e_1):=\min_{j\in e_1}d(i,j)$ and
$d(e_1,e_2):=\min_{i\in e_1,j\in e_2}d(i,j)$.
Similarly, for $J\subseteq E$, we write
$d(e_1,J):=\min_{e_2\in J}d(e_1,e_2)$, with the convention
$d(e_1,\emptyset)=\infty$.

\subsection{Haar second moments and partial swaps}

For an ensemble $\mathcal{E}$ of $n$-qubit unitaries,
we define its two-copy twirling channel as
\begin{equation}
\label{eq:pre-twirl}
    \Phi_{\mathcal{E}}(X)
    :=
    \mathbb E_{U\sim\mathcal{E}}
    \left[
    U^{\otimes 2}X(U^\dagger)^{\otimes 2}
    \right].
\end{equation}
We denote the Haar measure on $\mathrm{U}(2^n)$ by
$\mathrm H$.

Let $F$ denote the swap operator between two copies
of $\mathbb C^{2^n}$.
By Schur--Weyl duality, the Haar twirling channel
$\Phi_{\mathrm H}$ is the Hilbert--Schmidt orthogonal
projection onto $\operatorname{span}\{I,F\}$ and admits
the following explicit expression~\cite{mele2024introduction},
\begin{equation}
\label{eq:pre-haar}
    \Phi_{\mathrm H}(X)
    =
    \frac{\operatorname{Tr}(X)
    -2^{-n}\operatorname{Tr}(FX)}
    {4^n-1}\,I
    +
    \frac{\operatorname{Tr}(FX)
    -2^{-n}\operatorname{Tr}(X)}
    {4^n-1}\,F.
\end{equation}
In particular, for a Haar-random pure state
$\ket{\psi}\in\mathbb C^{2^n}$,
\begin{equation}
\label{eq:pre-pure}
    \mathbb E_\psi
    \left[
    (\ket{\psi}\bra{\psi})^{\otimes 2}
    \right]
    =
    \frac{I+F}{2^n(2^n+1)}.
\end{equation}

\begin{definition}[Partial swaps and Gram matrix]
\label{def:pre-swaps}
Let $F_i$ denote the swap operator between the two
copies of qubit $i$.
For $S,R\subseteq V$, define the partial swap operator
$F_S$ and the normalized Gram matrix $K$ by
\begin{equation}
    F_S:=\prod_{i\in S}F_i,
    \qquad
    K(S,R)
    :=
    \frac{1}{4^n}\operatorname{Tr}(F_SF_R),
\end{equation}
where each $F_i$ acts trivially on the remaining
qubits.
We denote by $\vec e_S$ the standard basis vector
indexed by $S$ in $\mathbb C^{2^n}$.
\end{definition}

The partial swap operators satisfy
\begin{equation}
    F_{\emptyset}=I,
    \qquad
    F_V=F,
    \qquad
    F_SF_R=F_{S\triangle R},
    \qquad
    \operatorname{Tr}(F_S)=2^{2n-|S|},
\end{equation}
where $\triangle$ denotes the symmetric difference, $S\triangle R:=(S\setminus R)\cup(R\setminus S)$.
Consequently,
\begin{equation}
\label{eq:pre-gram}
    K(S,R)=2^{-|S\triangle R|},
    \qquad
    K=K_1^{\otimes n},
    \qquad
    K_1=
    \begin{pmatrix}
        1&1/2\\
        1/2&1
    \end{pmatrix}.
\end{equation}

For a matrix $A$, we denote its induced $1$-norm by
\begin{equation}
    \|A\|_{1\to1}
    :=
    \sup_{\vec v\neq\vec 0}
    \frac{\|A\vec v\|_1}{\|\vec v\|_1}
    =
    \max_j\sum_i|A(i,j)|.
\end{equation}
We will use the following standard properties of
the induced $1$-norm~\cite{horn1991topics},
\begin{align}
\label{eq:pre-induced-norm}
    \|AB\|_{1\to1}
    &\leq
    \|A\|_{1\to1}\|B\|_{1\to1},\\
    \|A\otimes B\|_{1\to1}
    &=
    \|A\|_{1\to1}\|B\|_{1\to1}.
\end{align}
In particular,
\begin{equation}
\label{eq:pre-gram-norm}
    \|K_1\|_{1\to1}=\frac32,
    \qquad
    \|K_1^{-1}\|_{1\to1}=2,
    \qquad
    \|K^{-1}\vec e_S\|_1=2^n.
\end{equation}

\begin{lemma}[Boundary size]
\label{lem:boundary-size}
Let $G=(V,E)$ be a graph with maximum degree
$\texttt{deg}(G):=\max_{i\in V}\deg_G(i)$.
Then, for every $S\subseteq V$,
\begin{equation}
\label{eq:boundary-size}
    |\partial S|\leq\texttt{deg}(G)|S|.
\end{equation}
\end{lemma}

\begin{proof}
Every edge in $\partial S$ has exactly one endpoint
in $S$.
Thus, we can count the boundary edges by summing the
number of edges connecting each vertex in $S$ to
a vertex in $S^c$.
Consequently,
\begin{align*}
    |\partial S|
    &=
    \sum_{i\in S}
    |\{j\in S^c:\{i,j\}\in E\}|\\
    &\leq
    \sum_{i\in S}
    |\{j\in V:\{i,j\}\in E\}|\\
    &=
    \sum_{i\in S}\deg_G(i)\\
    &\leq
    \texttt{deg}(G)|S|.
\end{align*}
\end{proof}

\begin{lemma}[Boundary of a symmetric difference]
\label{lem:boundary-symmetric-difference}
    For any $S,R\subseteq V$, $\partial(S\triangle R)=\partial S\triangle\partial R$.
\end{lemma}

\begin{proof}
    For any edge $e\in E$, we have
    \begin{equation*}
    \begin{aligned}
        |e\cap(S\triangle R)|
        &=
        |e\cap S|+|e\cap R|
        -2|e\cap S\cap R|
        \\
        &\equiv
        |e\cap S|+|e\cap R|
        \pmod{2}.
    \end{aligned}
    \end{equation*}
    Since each edge contains exactly two vertices,
    $|e\cap S|$ is odd if and only if $e\in\partial S$.
    Consequently,
    \begin{equation*}
    \begin{aligned}
        e\in\partial(S\triangle R)
        &\iff
        |e\cap(S\triangle R)|\text{ is odd}
        \\
        &\iff
        |e\cap S|+|e\cap R|\text{ is odd}
        \\
        &\iff
        e\in\partial S\triangle\partial R.
    \end{aligned}
    \end{equation*}
    This completes the proof.
\end{proof}

\begin{lemma}[Gram matrix bound]
\label{lem:gram-bound}
    Let $G=(V,E)$ be a graph with $\texttt{deg}(G)\geq1$.
    Then, for any $S,R\subseteq V$, 
    \begin{equation}
        K(S,R)\leq2^{-|\partial S\triangle\partial R|/\texttt{deg}(G)}.
    \end{equation}
    In particular, if $\partial S\subseteq\partial R$,
    then $K(S,R)\leq2^{-(|\partial R|-|\partial S|)/\texttt{deg}(G)}$.
\end{lemma}

\begin{proof}
    By Eq.~\eqref{eq:pre-gram} and
    Lemmas~\ref{lem:boundary-size}
    and~\ref{lem:boundary-symmetric-difference},
    we obtain
    \begin{equation*}
    \begin{aligned}
        K(S,R)
        &=
        2^{-|S\triangle R|}
        \\
        &\leq
        2^{-|\partial(S\triangle R)|/\texttt{deg}(G)}
        \\
        &=
        2^{-|\partial S\triangle\partial R|/\texttt{deg}(G)}.
    \end{aligned}
    \end{equation*}
    The second claim follows from
    $|\partial S\triangle\partial R|
    =|\partial R|-|\partial S|$
    whenever $\partial S\subseteq\partial R$.
\end{proof}

\subsection{Probabilistic interpretation}

For the lower bound, we use the biased random walk
representation of the second-moment dynamics developed
in Ref.~\cite{dalzell2022random}.
The key idea is to describe the evolution of partial
swap operators by a classical Markov chain on subsets
of $V$.

Let $\Phi_{\mathrm H}^{(e)}$ denote the two-copy
Haar twirling channel acting on an edge
$e=\{i,j\}\in E$.
Applying Eq.~\eqref{eq:pre-haar} to the two-qubit
subsystem gives
\begin{equation}
\label{eq:pre-transfer}
    \Phi_{\mathrm H}^{(e)}(F_S)
    =
    \begin{cases}
        F_S,
        & |S\cap e|\in\{0,2\},\\[5pt]
        \displaystyle
        \frac25
        \left(F_{S\setminus e}+F_{S\cup e}\right),
        & |S\cap e|=1.
    \end{cases}
\end{equation}

When exactly one endpoint of $e$ belongs to $S$,
the two coefficients in Eq.~\eqref{eq:pre-transfer}
sum to $4/5$.
Consequently, these coefficients cannot be directly
interpreted as transition probabilities.

To obtain a probabilistic interpretation, we
normalize each partial swap operator by its trace,
\begin{equation}
\label{eq:pre-normalized-swap}
    \widehat F_S
    :=
    \frac{F_S}{\operatorname{Tr}(F_S)}
    =
    \frac{F_S}{2^{2n-|S|}}.
\end{equation}
Since every $\widehat F_S$ has unit trace and
the Haar twirling channel is trace preserving,
the coefficients in this normalized basis
necessarily sum to one.

Indeed, when $|S\cap e|=1$, we have
\begin{equation*}
    |S\setminus e|=|S|-1,
    \qquad
    |S\cup e|=|S|+1,
\end{equation*}
and hence
\begin{equation*}
    \frac{\operatorname{Tr}(F_{S\setminus e})}
    {\operatorname{Tr}(F_S)}
    =2,
    \qquad
    \frac{\operatorname{Tr}(F_{S\cup e})}
    {\operatorname{Tr}(F_S)}
    =\frac12.
\end{equation*}
It follows that
\begin{equation*}
\begin{aligned}
    \Phi_{\mathrm H}^{(e)}(\widehat F_S)
    &=
    \frac{\Phi_{\mathrm H}^{(e)}(F_S)}
    {\operatorname{Tr}(F_S)}
    \\
    &=
    \frac25
    \frac{F_{S\setminus e}+F_{S\cup e}}
    {\operatorname{Tr}(F_S)}
    \\
    &=
    \frac25\left(
    2\widehat F_{S\setminus e}
    +\frac12\widehat F_{S\cup e}
    \right)
    \\
    &=
    \frac45\widehat F_{S\setminus e}
    +\frac15\widehat F_{S\cup e}.
\end{aligned}
\end{equation*}

Combining the two cases, we obtain
\begin{equation}
\label{eq:pre-chain}
    \Phi_{\mathrm H}^{(e)}(\widehat F_S)
    =
    \begin{cases}
        \widehat F_S,
        & |S\cap e|\in\{0,2\},\\[5pt]
        \displaystyle
        \frac45\widehat F_{S\setminus e}
        +
        \frac15\widehat F_{S\cup e},
        & |S\cap e|=1.
    \end{cases}
\end{equation}

The coefficients are now nonnegative and sum to
one, defining a Markov chain on $2^V$.
Let $S_s$ denote the random subset after $s$
individual two-qubit gates.
Whenever both endpoints of the interacting edge
belong to $S_s$ or both lie outside $S_s$, the
subset remains unchanged.
Otherwise, the subset loses one vertex with
probability $4/5$ and gains one vertex with
probability $1/5$.
The resulting random walk is therefore biased
toward smaller subsets.

%

Let $e_1,\ldots,e_k$ be a prescribed sequence of
interacting pairs, and let $U_i$ denote a Haar-random
two-qubit gate acting on $e_i$ and trivially on the
remaining qubits.
All gates are drawn independently, giving rise to
the $n$-qubit unitary
\begin{equation}
    U=U_k\cdots U_1.
\end{equation}
We denote the corresponding unitary ensemble by
$\mathcal E$.


We next determine the initial distribution of
this Markov chain.
Consider two copies of the same random product state
\begin{equation}
    \ket{\psi}
    =
    \bigotimes_{i=1}^n\ket{\psi_i},
\end{equation}
where the single-qubit states are drawn independently
from the Haar measure, independently of the circuit.

By Eq.~\eqref{eq:pre-pure}, the averaged two-copy
state of a single qubit is
\begin{equation}
\begin{aligned}
    \mathbb E_{\psi_i}
    \left[
    (\ket{\psi_i}\bra{\psi_i})^{\otimes2}
    \right]
    &=
    \frac{I_i+F_i}{6}
    \\
    &=
    \frac23\frac{I_i}{4}
    +
    \frac13\frac{F_i}{2},
\end{aligned}
\end{equation}
where $I_i$ and $F_i$ denote the identity and swap
operators on the two copies of qubit $i$,
respectively.

Since $\operatorname{Tr}(I_i)=4$ and
$\operatorname{Tr}(F_i)=2$, both $I_i/4$ and
$F_i/2$ have unit trace.
Taking the tensor product over all qubits yields
the averaged initial two-copy state
\begin{equation}
\label{eq:pre-initial-state}
\begin{aligned}
    \rho_0
    &:=
    \mathbb E_\psi
    \left[
    (\ket{\psi}\bra{\psi})^{\otimes2}
    \right]
    \\
    &=
    \bigotimes_{i=1}^n
    \left(
    \frac23\frac{I_i}{4}
    +
    \frac13\frac{F_i}{2}
    \right)
    \\
    &=
    \sum_{S\subseteq V}
    \left(\frac13\right)^{|S|}
    \left(\frac23\right)^{n-|S|}
    \widehat F_S.
\end{aligned}
\end{equation}
Thus, each vertex belongs to the initial random
subset independently with probability $1/3$,
giving the initial distribution
\begin{equation}
\label{eq:pre-initial-distribution}
    \Pr(S_0=S)
    =
    \left(\frac13\right)^{|S|}
    \left(\frac23\right)^{n-|S|}.
\end{equation}

We now apply the same sequence of random gates
to both copies.
By the independence of the gates and the transition
rule in Eq.~\eqref{eq:pre-chain}, the averaged
two-copy state after $k$ gates is given by
\begin{equation}
\label{eq:pre-probability-state}
\begin{aligned}
    \rho_k
    &:=
    \Phi_{\mathcal E}(\rho_0)
    \\
    &=
    \mathbb E_{U_1,\ldots,U_k}
    \left[
    (U_k\cdots U_1)^{\otimes2}
    \rho_0
    (U_1^\dagger\cdots U_k^\dagger)^{\otimes2}
    \right]
    \\
    &=
    \left(
    \Phi_{\mathrm H}^{(e_k)}
    \circ\cdots\circ
    \Phi_{\mathrm H}^{(e_1)}
    \right)(\rho_0)
    \\
    &=
    \sum_{S\subseteq V}
    \Pr(S_k=S)\widehat F_S.
\end{aligned}
\end{equation}
Hence, the evolution of the averaged two-copy
state is fully characterized by the probability
distribution of the random subset $S_k$.

We now introduce the collision probability, which
connects this classical random walk to the
second-moment properties of random quantum circuits.

\begin{definition}[Collision probability]
\label{def:pre-collision}
For an $n$-qubit pure state $\ket{\psi}$ and an
$n$-qubit unitary $U$, let
\begin{equation}
    p_{U,\psi}(x)
    :=
    |\bra{x}U\ket{\psi}|^2
\end{equation}
denote the probability of obtaining an outcome
$x\in\{0,1\}^n$ when measuring $U\ket{\psi}$
in the computational basis.
The collision probability is the probability
that two independent samples drawn from this
distribution coincide, given by
\begin{equation}
    \sum_{x\in\{0,1\}^n}p_{U,\psi}(x)^2.
\end{equation}

For a unitary ensemble $\mathcal E$, we define
the mean collision probability as
\begin{equation}
\label{eq:pre-collision-definition}
\begin{aligned}
    Z
    &:=
    \mathbb E_{\psi,U}
    \left[
    \sum_{x\in\{0,1\}^n}p_{U,\psi}(x)^2
    \right]
    \\
    &=
    \mathbb E_{\psi,U}
    \left[
    \sum_{x\in\{0,1\}^n}
    |\bra{x}U\ket{\psi}|^4
    \right],
\end{aligned}
\end{equation}
where the expectation is taken over the random
product state $\ket{\psi}$ defined above and
$U\sim\mathcal E$.
We denote the corresponding mean collision
probability for a Haar-random unitary by
$Z_{\mathrm H}$.
\end{definition}

Equivalently, $Z$ is the probability of obtaining
identical measurement outcomes after applying the
same random unitary to two copies of the same
random product state.
In terms of the averaged two-copy state $\rho_k$,
we therefore have
\begin{equation}
\label{eq:pre-collision-state}
    Z
    =
    \sum_{x\in\{0,1\}^n}
    \bra{x,x}\rho_k\ket{x,x}.
\end{equation}

Since the two copies of $\ket{x}$ are identical,
swapping any subset of their qubits leaves
$\ket{x,x}$ unchanged.
Thus, for every $S\subseteq V$,
\begin{equation*}
\begin{aligned}
    \sum_{x\in\{0,1\}^n}
    \bra{x,x}\widehat F_S\ket{x,x}
    &=
    \frac{1}{\operatorname{Tr}(F_S)}
    \sum_{x\in\{0,1\}^n}
    \bra{x,x}F_S\ket{x,x}
    \\
    &=
    \frac{2^n}{\operatorname{Tr}(F_S)}
    \\
    &=
    \frac{2^n}{2^{2n-|S|}}
    \\
    &=
    \frac{2^{|S|}}{2^n}.
\end{aligned}
\end{equation*}

Substituting Eq.~\eqref{eq:pre-probability-state}
into Eq.~\eqref{eq:pre-collision-state}, we obtain
the probabilistic representation of the mean
collision probability~\cite{dalzell2022random},
\begin{equation}
\label{eq:pre-collision}
\begin{aligned}
    Z
    &=
    \sum_{x\in\{0,1\}^n}
    \bra{x,x}\rho_k\ket{x,x}
    \\
    &=
    \sum_{S\subseteq V}
    \Pr(S_k=S)
    \sum_{x\in\{0,1\}^n}
    \bra{x,x}\widehat F_S\ket{x,x}
    \\
    &=
    \sum_{S\subseteq V}
    \Pr(S_k=S)
    \frac{2^{|S|}}{2^n}
    \\
    &=
    \frac{1}{2^n}
    \mathbb E\!\left[2^{|S_k|}\right].
\end{aligned}
\end{equation}

For comparison, the corresponding Haar value
follows from Eq.~\eqref{eq:pre-pure},
\begin{equation}
\label{eq:pre-haar-collision}
\begin{aligned}
    Z_{\mathrm H}
    &=
    \sum_{x\in\{0,1\}^n}
    \bra{x,x}
    \frac{I+F}{2^n(2^n+1)}
    \ket{x,x}
    \\
    &=
    \frac{2}{2^n+1}.
\end{aligned}
\end{equation}

Equation~\eqref{eq:pre-collision} shows that the
mean collision probability depends on the final
configuration of the biased random walk only
through the size of the random subset $S_k$.
This observation forms the basis of our lower
bound proof.

\subsection{Standard inequalities}

We recall two standard inequalities that will be
used in the proofs of the upper and lower bounds.

\textit{H\"older's inequality.}
For any two nonnegative vectors
$\mathbf a,\mathbf b\in\mathbb R_{\geq0}^m$
and $0<\theta<1$, we have
\begin{equation}
\label{eq:pre-holder}
    \sum_{i=1}^m
    [\mathbf a]_i^{1-\theta}
    [\mathbf b]_i^\theta
    \leq
    \left(\sum_{i=1}^m[\mathbf a]_i\right)^{1-\theta}
    \left(\sum_{i=1}^m[\mathbf b]_i\right)^\theta.
\end{equation}
In particular, setting $\theta=1/2$ yields
the Cauchy--Schwarz inequality.
Furthermore, choosing
$\mathbf a=(1,x)^\top$ and
$\mathbf b=(1,y)^\top$ gives
\begin{equation}
\label{eq:pre-holder-log}
    1+x^{1-\theta}y^\theta
    \leq
    (1+x)^{1-\theta}(1+y)^\theta
\end{equation}
for all $x,y\geq0$.

\textit{Jensen's inequality.}
Let $f:I\to\mathbb R$ be a convex function
on an interval $I\subseteq\mathbb R$ and
let $X$ be a random variable taking values in $I$.
Provided that the expectations exist and are finite,
we have
\begin{equation}
\label{eq:pre-jensen}
    f(\mathbb E[X])
    \leq
    \mathbb E[f(X)].
\end{equation}
In particular, since $x\mapsto a^x$ is convex
for any $a>0$, we obtain
\begin{equation}
\label{eq:pre-jensen-exp}
    \mathbb E[a^X]
    \geq
    a^{\mathbb E[X]}.
\end{equation}

\subsection{Zeta transform and inclusion--exclusion}

The zeta transform on the Boolean lattice~\cite{stanley2011enumerative} provides
a convenient way to relate functions defined by
exact boundary conditions to those defined by
boundary inclusion. For $J,J'\subseteq E$, define the zeta matrix by
\begin{equation}
\label{eq:pre-zeta}
    \zeta(J,J')
    :=
    \begin{cases}
        1,&J\subseteq J',\\
        0,&\text{otherwise}.
    \end{cases}
\end{equation}

Let $\mathcal V$ be a vector space and let
$f:2^E\to\mathcal V$.
The action of the zeta matrix on $f$ is given by
\begin{equation}
\label{eq:pre-zeta-action}
\begin{aligned}
    (\zeta f)(J)
    &:=
    \sum_{J'\subseteq E}
    \zeta(J,J')f(J')
    \\
    &=
    \sum_{J\subseteq J'\subseteq E}
    f(J').
\end{aligned}
\end{equation}
Thus, the zeta transform sums the values of $f$
over all supersets of $J$. For example, consider $E=\{e_1,e_2\}$.
Then
\begin{equation*}
\begin{aligned}
    (\zeta f)(\emptyset)
    &=
    f(\emptyset)+f(\{e_1\})
    +f(\{e_2\})+f(E),\\
    (\zeta f)(\{e_1\})
    &=
    f(\{e_1\})+f(E),\\
    (\zeta f)(\{e_2\})
    &=
    f(\{e_2\})+f(E),\\
    (\zeta f)(E)
    &=
    f(E).
\end{aligned}
\end{equation*}

In particular, if $f(J)$ represents the contribution
from configurations whose boundary is exactly $J$,
then $(\zeta f)(J)$ represents the total contribution
from configurations whose boundary contains $J$. We recall two standard properties of the zeta
matrix on the Boolean lattice.

\begin{lemma}[Inverse of the zeta matrix~\cite{stanley2011enumerative}]
\label{lem:pre-zeta-inverse}
For any $J,J'\subseteq E$,
\begin{equation}
\label{eq:pre-inverse}
    \zeta^{-1}(J,J')
    =
    \begin{cases}
        (-1)^{|J'|-|J|},&J\subseteq J',\\
        0,&\text{otherwise}.
    \end{cases}
\end{equation}
Consequently, for any $f:2^E\to\mathcal V$,
\begin{equation}
\label{eq:pre-inverse-action}
    (\zeta^{-1}f)(J)
    =
    \sum_{J\subseteq J'\subseteq E}
    (-1)^{|J'|-|J|}f(J').
\end{equation}
\end{lemma}

The inverse zeta transform assigns alternating
signs according to the number of additional edges.
For instance, when $E=\{e_1,e_2\}$,
\begin{equation*}
\begin{aligned}
    (\zeta^{-1}f)(\emptyset)
    &=
    f(\emptyset)-f(\{e_1\})
    -f(\{e_2\})+f(E),\\
    (\zeta^{-1}f)(\{e_1\})
    &=
    f(\{e_1\})-f(E),\\
    (\zeta^{-1}f)(\{e_2\})
    &=
    f(\{e_2\})-f(E),\\
    (\zeta^{-1}f)(E)
    &=
    f(E).
\end{aligned}
\end{equation*}

In particular, for any $f,g:2^E\to\mathcal V$,
the relation $g=\zeta f$ is equivalent to
$f=\zeta^{-1}g$.
This gives the inclusion--exclusion identity
\begin{equation}
\label{eq:pre-inclusion}
    g(J)
    =
    \sum_{J\subseteq J'\subseteq E}
    f(J')
    \quad\Longleftrightarrow\quad
    f(J)
    =
    \sum_{J\subseteq J'\subseteq E}
    (-1)^{|J'|-|J|}g(J'),
\end{equation}
where both identities are understood to hold
for all $J\subseteq E$. We next consider repeated applications of the
zeta transform.

\begin{lemma}[Powers of the zeta matrix~\cite{stanley2011enumerative}]
\label{lem:pre-zeta-power}
For any $J,J'\subseteq E$ and any nonnegative
integer $k$,
\begin{equation}
\label{eq:pre-power}
    \zeta^k(J,J')
    =
    \begin{cases}
        k^{|J'|-|J|},&J\subseteq J',\\
        0,&\text{otherwise},
    \end{cases}
\end{equation}
where we adopt the convention $0^0=1$.
Consequently, for any $f:2^E\to\mathcal V$,
\begin{equation}
\label{eq:pre-power-action}
    (\zeta^k f)(J)
    =
    \sum_{J\subseteq J'\subseteq E}
    k^{|J'|-|J|}f(J').
\end{equation}
\end{lemma}

Here, $\zeta^k$ denotes the $k$th matrix power of
$\zeta$, corresponding to $k$ successive applications
of the zeta transform.
For example, when $E=\{e_1,e_2\}$, applying the
zeta transform twice gives
\begin{equation*}
\begin{aligned}
    (\zeta^2f)(\emptyset)
    &=
    \sum_{J\subseteq E}(\zeta f)(J)
    \\
    &=
    (\zeta f)(\emptyset)
    +(\zeta f)(\{e_1\})
    +
    (\zeta f)(\{e_2\})
    +(\zeta f)(E)
    \\
    &=
    f(\emptyset)
    +2f(\{e_1\})
    +
    2f(\{e_2\})+4f(E).
\end{aligned}
\end{equation*}
More generally, each additional edge in
$J'\setminus J$ contributes a factor of $k$
after $k$ successive applications of the
zeta transform. The following identity is an immediate consequence
of Lemma~\ref{lem:pre-zeta-power}.

\begin{lemma}[Product of zeta matrix powers]
\label{lem:pre-zeta-product}
For any $J\subseteq J'\subseteq E$ and nonnegative
integers $i,j$,
\begin{equation}
\label{eq:pre-zeta-product}
    \sum_{J\subseteq P\subseteq J'}
    i^{|P|-|J|}
    j^{|J'|-|P|}
    =
    (i+j)^{|J'|-|J|}.
\end{equation}
\end{lemma}

\begin{proof}
By Lemma~\ref{lem:pre-zeta-power} and the definition
of matrix multiplication, we have
\begin{equation*}
\begin{aligned}
    \sum_{J\subseteq P\subseteq J'}
    i^{|P|-|J|}
    j^{|J'|-|P|}
    &=
    \sum_{J\subseteq P\subseteq J'}
    \zeta^i(J,P)\zeta^j(P,J')
    \\
    &\quad=
    \sum_{P\subseteq E}
    \zeta^i(J,P)\zeta^j(P,J')
    \\
    &\quad=
    (\zeta^i\zeta^j)(J,J')
    \\
    &\quad=
    \zeta^{i+j}(J,J')
    \\
    &\quad=
    (i+j)^{|J'|-|J|}.
\end{aligned}
\end{equation*}
The second equality follows since
$\zeta^i(J,P)\zeta^j(P,J')$ vanishes unless
$J\subseteq P\subseteq J'$.
\end{proof}






\subsection{Exponential decay of a sequence}

We conclude this section with an elementary
recurrence bound that will be used to establish
exponential convergence in the number of blocks.

\begin{lemma}[Exponential decay]
    \label{lem:pre-decay}
    Let $(a_n)_{n\geq0}$ be a nonnegative sequence
    satisfying $a_0\leq\alpha$ and
    \begin{equation}
        a_{n+1}\leq\beta a_n+\alpha\beta^n
    \end{equation}
    for some $\alpha\geq0$ and $0<\beta<1$.
    Then
    \begin{equation}
        a_n\leq C_0r^n,
    \end{equation}
    where $C_0:=\frac{2\alpha}{1-\beta}, r:=\frac{1+\beta}{2}<1$.
\end{lemma}

\begin{proof}
    The claim holds at $n=0$ since $a_0\leq\alpha\leq\frac{2\alpha}{1-\beta}=C_0$.
    Assuming $a_n\leq C_0r^n$ and using $\beta\leq r$,
    we obtain
    \begin{align*}
        a_{n+1}
        &\leq \beta C_0r^n+\alpha\beta^n\\
        &\leq (\beta C_0+\alpha)r^n\\
        &=C_0r^{n+1}.
    \end{align*}
    This completes the induction.
\end{proof}

\section{Proof of the upper bound}
\label{app:upper-bound}

We first prove Theorem~\ref{thm:upper-bound}
for two-dimensional square lattices.
In Sec.~\ref{app:upper-generalization},
we explain how the proof extends to general
interaction graphs with polynomial growth,
including hypercubic lattices in any fixed
spatial dimension.
For circuits alternating between one-dimensional random
circuits along rows and columns, a depth of $O(\sqrt n)$
suffices at fixed design order and fixed additive
error~\cite{harrow2023approximate}.
For higher-dimensional brickwork circuits, a spectral
analysis of the corresponding transfer matrices gives
a depth bound of $O(n+\log(1/\epsilon))$ for
approximate unitary $2$-designs in diamond
norm~\cite{belkin2024approximate}.
In that argument, converting the spectral gap into a
bound on the diamond-norm error introduces a prefactor
exponential in $n$.
Even a constant spectral gap therefore gives a
linear-depth upper bound at fixed accuracy.

We show that logarithmic depth suffices for
two-dimensional brickwork circuits to form
relative-error approximate unitary $2$-designs.
Our proof proceeds in three steps.
First, we express the second-moment dynamics in the
basis of partial swaps and relate the resulting
transfer matrices to the relative design error.
Second, we bound the contribution of each swap
configuration.
A large boundary leads to strong contraction within
a single block.
For small boundaries, we trace the boundary conditions
backward through the circuit to exploit the contraction
accumulated over earlier blocks.
Finally, we combine these two estimates using the
zeta transform and the inclusion--exclusion principle
to derive a recurrence relation that yields
\begin{equation}
\label{eq:upper-main-bound}
    \log(1+\epsilon_{\mathrm{des}})
    \leq c_0ne^{-c_1d},
\end{equation}
where $d$ denotes the circuit depth and $c_0,c_1>0$
are constants independent of $n$ and $d$.
In this proof, $\epsilon_{\mathrm{des}}$ denotes the relative
design error of the depth-$d$ circuit, and $\epsilon$ is the
prescribed tolerance.
Since $\log(1+\epsilon)\geq\epsilon/2$
for $0<\epsilon<1$, choosing
$d\geq\frac{1}{c_1}\log\frac{2c_0n}{\epsilon}$
ensures that
\begin{align*}
    \log(1+\epsilon_{\mathrm{des}})
    &\leq c_0ne^{-c_1d}\\
    &\leq\frac{\epsilon}{2}\\
    &\leq\log(1+\epsilon),
\end{align*}
and hence $\epsilon_{\mathrm{des}}\leq\epsilon$.
Therefore, a circuit depth of
$d=O(\log(n/\epsilon))$ suffices to form a
relative-error $\epsilon$-approximate unitary
$2$-design.

\subsection{Transfer matrices for partial swaps}
\label{app:upper-notation}

Fix a connected square-lattice graph $G=(V,E)$
on $n\geq2$ vertices.
Let $M_t\subseteq E$ denote the matching associated
with the $t$th layer.
We assume $d\geq4$ and require every complete block
of four layers to cover all edges of the same graph,
\begin{equation}
\label{eq:upper-block-condition}
    \bigcup_{j=1}^4 M_{4(r-1)+j}=E,
    \qquad
    1\leq r\leq\lfloor d/4\rfloor.
\end{equation}
The order of the layers may vary between blocks.
We fix the sequence of matchings throughout the proof
and average over the independent Haar-random
two-qubit gates.

We first introduce a transfer-matrix representation
of the second-moment dynamics using the partial
swap operators $F_S$.
By Eq.~\eqref{eq:pre-transfer}, the two-copy Haar
twirl on an edge $e=\{i,j\}$ preserves the linear
span of these operators.
We therefore define the transfer matrix
$L_e\in\mathbb R^{2^n\times2^n}$ by
\begin{align*}
    \Phi_{\mathrm H}^{(e)}(F_S)
    &=
    \begin{cases}
        F_S,
        &e\notin\partial S,\\[4pt]
        \dfrac25
        \left(F_{S\setminus e}+F_{S\cup e}\right),
        &e\in\partial S
    \end{cases}
    \\
    &=
    \sum_{R\subseteq V}L_e(R,S)F_R.
\end{align*}

Writing $\mathbf e_S$ for the standard basis vector
indexed by $S$, we equivalently have
\begin{equation}
\label{eq:upper-local}
    L_e\mathbf e_S
    =
    \begin{cases}
        \mathbf e_S,
        &e\notin\partial S,\\[4pt]
        \dfrac25
        \left(
            \mathbf e_{S\setminus e}
            +\mathbf e_{S\cup e}
        \right),
        &e\in\partial S.
    \end{cases}
\end{equation}
In particular, $L_e$ is entrywise nonnegative,
with column sums
\begin{equation*}
    \|L_e\mathbf e_S\|_1
    =
    \begin{cases}
        1,&e\notin\partial S,\\[3pt]
        \dfrac45,&e\in\partial S.
    \end{cases}
\end{equation*}

Since the edges in $M_t$ are pairwise disjoint,
their transfer matrices commute.
The transfer matrix of layer $t$ is therefore
\begin{equation*}
    L_t:=\prod_{e\in M_t}L_e,
    \qquad
    \|L_e\|_{1\to1}=\|L_t\|_{1\to1}=1.
\end{equation*}
The norm equalities follow because every factor
has column sums at most one and fixes
$\mathbf e_{\emptyset}$.

An additional property follows from the
self-adjointness of the Haar twirling channel
with respect to the Hilbert--Schmidt inner product.
Indeed, for any $R,S\subseteq V$,
\begin{align*}
    (KL_e)(R,S)
    &=
    \frac{1}{4^n}
    \operatorname{Tr}\left[
        F_R\Phi_{\mathrm H}^{(e)}(F_S)
    \right]
    \\
    &=
    \frac{1}{4^n}
    \operatorname{Tr}\left[
        \Phi_{\mathrm H}^{(e)}(F_R)F_S
    \right]
    \\
    &=
    (L_e^\top K)(R,S).
\end{align*}
Consequently, using commutativity within each layer,
\begin{equation}
\label{eq:upper-adjoint}
    KL_e=L_e^\top K,
    \qquad
    KL_t=L_t^\top K.
\end{equation}

We next introduce the coefficient matrix describing
the second-moment dynamics after $t$ layers.
{
To see how this matrix arises, consider the full circuit.
As shown in the next subsection, the second-moment channel has the expansion
\begin{equation*}
    \Phi_{\mathcal E}(X)
    =\frac{1}{4^n}\sum_{S,R\subseteq V}
    (L_d\cdots L_1K^{-1})(S,R)F_S\operatorname{Tr}(F_RX).
\end{equation*}
Here $K^{-1}$ gives the coefficients of the projection onto the partial swap basis, and $L_d\cdots L_1$ propagates them through the circuit.
}

\begin{definition}[Coefficient matrix]
\label{def:upper-coefficient}
For $0\leq t\leq d$, define
\begin{equation*}
    B_t:=L_t\cdots L_1K^{-1},
\end{equation*}
where $K$ is the Gram matrix introduced in
Definition~\ref{def:pre-swaps}.
We adopt the convention that an empty product is
the identity, so that $B_0=K^{-1}$.
\end{definition}

The factor $K^{-1}$ accounts for the
nonorthogonality of the partial swap operators.
We establish the precise relation between $B_t$
and the second-moment channel in the following
subsection.

Recall that the range of the global Haar twirling
channel is
$\operatorname{span}\{F_{\emptyset},F_V\}
=\operatorname{span}\{I,F\}$.
{As we show below, the deviation from the Haar channel can therefore be bounded by the sum of the absolute values of the coefficients associated with nonconstant output configurations.}
This motivates the following definition.

\begin{definition}[Total contribution of nonconstant
swap configurations]
\label{def:upper-D}
Let $\mathcal S_*:=2^V\setminus\{\emptyset,V\}$.
For $0\leq t\leq d$, define
\begin{equation*}
    D_t
    :=
    \sum_{S\in\mathcal S_*}
    \sum_{R\subseteq V}|B_t(S,R)|
    =
    \sum_{S\in\mathcal S_*}
    \|B_t^\top\mathbf e_S\|_1.
\end{equation*}
\end{definition}

The initial value satisfies
\begin{align*}
    D_0
    &=
    \sum_{S\in\mathcal S_*}
    \|K^{-1}\mathbf e_S\|_1
    \\
    &=
    (2^n-2)2^n
    \tag*{(by Eq.~\eqref{eq:pre-gram-norm})}
    \\
    &\leq4^n.
\end{align*}

{The following lemma relates $D_d$ to the relative design error.}

\subsection{From partial swaps to the relative design error}
\label{app:upper-error}

\begin{lemma}[Relative design error]
\label{lem:upper-error}
The relative design error of the circuit ensemble
$\mathcal E$ satisfies
\begin{equation*}
    \epsilon_{\mathrm{des}}\leq2D_d.
\end{equation*}
\end{lemma}

\begin{proof}
{We first express the second-moment channel in terms of the coefficient matrix $B_d$. We then show that only nonconstant swap configurations contribute to the deviation from the Haar channel and use the Choi representation to bound the relative design error.}

Let $\Phi_{\mathrm H}^{(i)}$ denote the two-copy
Haar twirling channel acting on qubit $i$.
The product of these channels is the Hilbert--Schmidt
orthogonal projection onto the linear span of
the partial swap operators.

Since these operators are nonorthogonal, the
projection is expressed in terms of the inverse
Gram matrix as
\begin{equation}
\label{eq:upper-local-projection}
    \left(
        \prod_{i\in V}\Phi_{\mathrm H}^{(i)}
    \right)(X)
    =
    \frac{1}{4^n}
    \sum_{S,R\subseteq V}
    K^{-1}(S,R)F_S\operatorname{Tr}(F_RX).
\end{equation}
Indeed, the right-hand side lies in the span of
the partial swaps and has the same inner product
with every $F_T$ as $X$,
\begin{align*}
    \frac{1}{4^n}
    \sum_{S,R\subseteq V}
    K^{-1}(S,R)
    \operatorname{Tr}(F_TF_S)
    \operatorname{Tr}(F_RX)
    &=
    \sum_{R\subseteq V}
    (KK^{-1})(T,R)\operatorname{Tr}(F_RX)
    \\
    &=
    \operatorname{Tr}(F_TX).
\end{align*}

Since every qubit participates in at least one
gate in the first block, each single-qubit Haar
twirl commutes with all preceding gates that leave
the corresponding qubit untouched and is absorbed
by the first gate acting on that qubit by Haar
invariance.
Thus,
\begin{equation*}
    \Phi_{\mathcal E}
    =
    \Phi_{\mathcal E}
    \circ
    \left(
        \prod_{i\in V}\Phi_{\mathrm H}^{(i)}
    \right).
\end{equation*}

Combining Eq.~\eqref{eq:upper-local-projection}
with Definition~\ref{def:upper-coefficient}, we obtain
\begin{align*}
    \Phi_{\mathcal E}(X)
    &=
    \frac{1}{4^n}
    \sum_{S,R\subseteq V}
    K^{-1}(S,R)
    \Phi_{\mathcal E}(F_S)
    \operatorname{Tr}(F_RX)
    \\
    &=
    \frac{1}{4^n}
    \sum_{S,R,T\subseteq V}
    (L_d\cdots L_1)(T,S)
    K^{-1}(S,R)
    F_T\operatorname{Tr}(F_RX)
    \\
    &=
    \frac{1}{4^n}
    \sum_{S,R\subseteq V}
    B_d(S,R)F_S\operatorname{Tr}(F_RX).
\end{align*}

We now use the fact that
$\Phi_{\mathrm H}\circ\Phi_{\mathcal E}
=\Phi_{\mathrm H}$.
Since $\Phi_{\mathrm H}$ fixes both
$F_{\emptyset}=I$ and $F_V=F$, the contributions
of the two constant configurations vanish in the
difference between the two channels.
Consequently,
\begin{align*}
    (\Phi_{\mathcal E}-\Phi_{\mathrm H})(X)
    &=
    (\Phi_{\mathcal E}
    -\Phi_{\mathrm H}\circ\Phi_{\mathcal E})(X)
    \\
    &=
    \frac{1}{4^n}
    \sum_{S\in\mathcal S_*}
    \sum_{R\subseteq V}
    B_d(S,R)
    \bigl(F_S-\Phi_{\mathrm H}(F_S)\bigr)
    \operatorname{Tr}(F_RX).
\end{align*}

We use the unnormalized Choi matrix with the
input register first, so that the map
$X\mapsto A\operatorname{Tr}(BX)$ has Choi
matrix $B^\top\otimes A$.
Since $\|F_S\|_\infty=1$ and the Haar twirl
is an average of unitary conjugations, we obtain
\begin{align*}
    \|\operatorname{Choi}(
    \Phi_{\mathcal E}-\Phi_{\mathrm H})\|_\infty
    &=
    \left\|
    \frac{1}{4^n}
    \sum_{S\in\mathcal S_*}
    \sum_{R\subseteq V}
    B_d(S,R)F_R^\top
    \otimes
    \bigl(F_S-\Phi_{\mathrm H}(F_S)\bigr)
    \right\|_\infty
    \\
    &\leq
    \frac{1}{4^n}
    \sum_{S\in\mathcal S_*}
    \sum_{R\subseteq V}
    |B_d(S,R)|
    \|F_R^\top\|_\infty
    \|F_S-\Phi_{\mathrm H}(F_S)\|_\infty
    \\
    &\leq
    \frac{2}{4^n}
    \sum_{S\in\mathcal S_*}
    \sum_{R\subseteq V}|B_d(S,R)|
    \\
    &=
    \frac{2D_d}{4^n}.
\end{align*}

It remains to convert this operator norm bound
into a relative-error bound.
Let $P_\pm=(I\pm F)/2$ denote the projectors
onto the symmetric and antisymmetric subspaces,
respectively.

Since every $U^{\otimes2}$ commutes with $F$,
it has no matrix elements between the two
subspaces.
Its vectorization therefore lies in the range of
$\sum_{\sigma=\pm}P_\sigma^\top\otimes P_\sigma$.
The Choi matrix of the circuit ensemble is
supported on this range.

On the other hand, Eq.~\eqref{eq:pre-haar} gives
\begin{align*}
    \operatorname{Choi}(\Phi_{\mathrm H})
    &=
    \sum_{\sigma=\pm}
    \frac{P_\sigma^\top\otimes P_\sigma}
    {\operatorname{Tr}(P_\sigma)}
    \\
    &\succeq
    \frac{1}{4^n}
    \sum_{\sigma=\pm}
    P_\sigma^\top\otimes P_\sigma.
\end{align*}

Since the smallest nonzero eigenvalue of
$\operatorname{Choi}(\Phi_{\mathrm H})$ is at least
$4^{-n}$, combining the above support condition
with the operator norm bound yields
\begin{align*}
    -2D_d\operatorname{Choi}(\Phi_{\mathrm H})
    \preceq
    \operatorname{Choi}(\Phi_{\mathcal E})
    -\operatorname{Choi}(\Phi_{\mathrm H})
    \preceq
    2D_d\operatorname{Choi}(\Phi_{\mathrm H}).
\end{align*}
By the Choi criterion for complete positivity,
this is equivalent to
\begin{equation*}
    (1-2D_d)\Phi_{\mathrm H}
    \preceq_{\mathrm{CP}}
    \Phi_{\mathcal E}
    \preceq_{\mathrm{CP}}
    (1+2D_d)\Phi_{\mathrm H}.
\end{equation*}
Therefore, by Eq.~\eqref{eq:intro-design},
\begin{equation*}
    \epsilon_{\mathrm{des}}\leq 2D_d.
\end{equation*}
\end{proof}

\subsection{Contraction within a single block}
\label{app:upper-forward}

{By Lemma~\ref{lem:upper-error}, it suffices to bound $D_d$ to control the relative design error. In particular, to establish Eq.~\eqref{eq:upper-main-bound}, it suffices to show that $\log(1+D_d)$ decays exponentially with the circuit depth, with a prefactor linear in $n$.}
{To this end, we derive a recurrence relating $D_{t+4}$ to $D_t$. We begin by showing that the contribution of each swap configuration to $D_t$ is suppressed over a single block by a factor that decreases exponentially with its boundary size.}

\begin{lemma}[Column-sum contraction]
\label{lem:upper-column}
    Let $Q=L_{a_M}\cdots L_{a_1}$ be an ordered
    product of gate transfer matrices such that
    every edge of $G$ appears at least once in
    $a_1,\ldots,a_M$.
    Then, for any $S\subseteq V$,
    \begin{equation*}
        \|Q\mathbf e_S\|_1
        \leq
        \left(\frac45\right)^{|\partial S|/4}.
    \end{equation*}
\end{lemma}
\begin{proof}
    Starting from $S_0=S$, generate a random
    sequence $\mathbf S=(S_1,\ldots,S_M)$
    by setting
    \begin{equation*}
        S_j=
        \begin{cases}
            S_{j-1},
            &a_j\notin\partial S_{j-1},\\[3pt]
            S_{j-1}\setminus a_j
            \text{ or } S_{j-1}\cup a_j,
            &a_j\in\partial S_{j-1},
        \end{cases}
    \end{equation*}
    where the two outcomes in the second case
    are chosen with equal probability.
    We denote the resulting path by
    \begin{equation*}
        \texttt{path}(\mathbf S)
        :=(S_0,S_1,\ldots,S_M).
    \end{equation*}
    Let
    \begin{equation*}
        m(\mathbf S):=
        \sum_{j=1}^M
        \mathbf 1_{\{a_j\in\partial S_{j-1}\}}
    \end{equation*}
    denote the number of disagreements along
    the path, i.e., the number of steps $j$
    for which $w(S_{j-1})_{a_j}\in\{01,10\}$.
    Each possible path therefore occurs with
    probability
    \begin{equation*}
        \Pr[\texttt{path}(\mathbf S)]
        =
        2^{-m(\mathbf S)}.
    \end{equation*}

    We first show that every path satisfies
    $m(\mathbf S)\geq|\partial S|/4$.
    Let
    \begin{equation*}
        U:=\bigcup_{j=1}^M
        (S_j\triangle S_{j-1})
    \end{equation*}
    be the set of vertices whose bits change
    at least once along the path.
    Since each disagreement changes exactly
    one bit, $|U|\leq m(\mathbf S)$.

    For every $e\in\partial S$, the two endpoints
    initially disagree but agree immediately
    after the gate acting on $e$.
    Since every edge is covered, at least one
    endpoint of each initial boundary edge
    must therefore belong to $U$.
    As each vertex is incident to at most four
    edges, we obtain
    $|\partial S|\leq4|U|\leq4m(\mathbf S)$.

    Expanding the matrix product over all
    possible paths and using
    Eq.~\eqref{eq:upper-local} and the
    nonnegativity of the transfer matrices,
    we obtain
    \begin{align}
        \|Q\mathbf e_S\|_1
        &=
        \sum_{R\subseteq V}Q(R,S)
        \notag\\
        &=
        \sum_{\mathbf S}
        \prod_{j=1}^M
        L_{a_j}(S_j,S_{j-1})
        \notag\\
        &=
        \sum_{\mathbf S}
        \left(\frac25\right)^{m(\mathbf S)}
        \notag\\
        &=
        \sum_{\mathbf S}
        \Pr[\texttt{path}(\mathbf S)]
        \left(\frac45\right)^{m(\mathbf S)}
        \notag\\
        &=
        \mathbb E_{\mathbf S}\left[
            \left(\frac45\right)^{m(\mathbf S)}
        \right]
        \label{eq:upper-path}\\
        &\leq
        \left(\frac45\right)^{|\partial S|/4}.
        \tag*{\qedhere}
    \end{align}
\end{proof}

\begin{lemma}[Forward contraction]
\label{lem:upper-forward}
    Let $t=4(r-1)$ with $t+4\leq d$ and
    $\lambda:=\frac14\log(5/4)$.
    Then,
    \begin{equation*}
        D_{t+4}
        \leq
        \sum_{S\in\mathcal S_*}
        e^{-\lambda|\partial S|}
        \|B_t^\top\mathbf e_S\|_1.
    \end{equation*}
\end{lemma}
\begin{proof}
    Let $Q=L_{t+4}\cdots L_{t+1}$, so that
    $B_{t+4}=QB_t$.
    Since $Q$ fixes both $\mathbf e_{\emptyset}$
    and $\mathbf e_V$, we have $Q(R,S)=0$
    whenever $R\in\mathcal S_*$ and
    $S\in\{\emptyset,V\}$.
    Using the triangle inequality, the
    nonnegativity of $Q$, and
    Lemma~\ref{lem:upper-column}, we obtain
    \begin{align*}
        D_{t+4}
        &=
        \sum_{R\in\mathcal S_*}
        \|B_{t+4}^\top\mathbf e_R\|_1
        \\
        &=
        \sum_{R\in\mathcal S_*}
        \|B_t^\top Q^\top\mathbf e_R\|_1
        \\
        &=
        \sum_{R\in\mathcal S_*}
        \left\|
            \sum_{S\in\mathcal S_*}
            Q(R,S)B_t^\top\mathbf e_S
        \right\|_1
        \\
        &\leq
        \sum_{R,S\in\mathcal S_*}
        Q(R,S)\|B_t^\top\mathbf e_S\|_1
        \\
        &\leq
        \sum_{S\in\mathcal S_*}
        \|Q\mathbf e_S\|_1
        \|B_t^\top\mathbf e_S\|_1
        \\
        &\leq
        \sum_{S\in\mathcal S_*}
        e^{-\lambda|\partial S|}
        \|B_t^\top\mathbf e_S\|_1.
        \tag*{\qedhere}
    \end{align*}
\end{proof}

The same argument applied to a single layer,
together with $\|L_{t+1}\|_{1\to1}=1$, implies
\begin{equation}
\label{eq:upper-monotonicity}
    D_{t+1}\leq D_t,
    \qquad 0\leq t<d.
\end{equation}

Lemma~\ref{lem:upper-forward} shows that
configurations with large boundaries undergo
strong contraction within a single block.
However, using only the fact that
$|\partial S|\geq1$ for $S\in\mathcal S_*$
would give
\begin{equation*}
    D_{4r}
    \leq e^{-\lambda r}D_0
    \leq4^ne^{-\lambda r},
\end{equation*}
which yields only a linear-depth upper bound
at fixed accuracy.
We therefore need a more refined estimate for
configurations with small boundaries.

For an integer $p\geq2$ to be fixed below,
let $\tau:=\lambda/\log p$.
Since $e^{-\lambda}=p^{-\tau}$ and
$0<\tau<1$, applying H\"older's inequality
in Eq.~\eqref{eq:pre-holder} gives
\begin{align}
    D_{t+4}
    &\leq
    \sum_{S\in\mathcal S_*}
    e^{-\lambda|\partial S|}
    \|B_t^\top\mathbf e_S\|_1
    \tag*{(by Lemma~\ref{lem:upper-forward})}
    \\
    &=
    \sum_{S\in\mathcal S_*}
    \|B_t^\top\mathbf e_S\|_1^{1-\tau}
    \left(
        p^{-|\partial S|}
        \|B_t^\top\mathbf e_S\|_1
    \right)^\tau
    \notag\\
    &\leq
    D_t^{1-\tau}
    \left(
        \sum_{S\in\mathcal S_*}
        p^{-|\partial S|}
        \|B_t^\top\mathbf e_S\|_1
    \right)^\tau.
    \label{eq:upper-forward-holder}
\end{align}

It remains to bound the weighted sum in
Eq.~\eqref{eq:upper-forward-holder} by exploiting
the contraction accumulated over the preceding
blocks.

\subsection{Estimates for prescribed boundary edges}
\label{app:upper-aux}

To control the contribution of configurations with
small boundaries, we examine how boundary conditions
propagate backward through the circuit.

For an edge subset $J\subseteq E$, define
\begin{equation*}
    \mathcal H_J
    :=
    \left\{
        \mathbf h\in\mathbb C^{2^n}:
        [\mathbf h]_R=0
        \text{ whenever }J\nsubseteq\partial R
    \right\}.
\end{equation*}
Thus, a test vector $\mathbf h\in\mathcal H_J$
selects configurations whose boundaries contain
every edge in $J$.

Consider the beginning of the $r$th block,
corresponding to $t=4(r-1)$.
We index the preceding blocks in reverse order
by $\ell=1,\ldots,r-1$.

At the $\ell$th block counted backward, several
boundary edges can be treated simultaneously if
they are sufficiently far apart.
To quantify this separation, define
\begin{equation*}
    \nu_\ell(J)
    :=
    \max\bigl\{
        |P|:P\subseteq J,\ 
        d(e_1,e_2)>8\ell
        \text{ for all distinct }e_1,e_2\in P
    \bigr\}.
\end{equation*}
In other words, $\nu_\ell(J)$ is the maximum number
of edges in $J$ whose pairwise distances exceed
$8\ell$.
The maximum is taken separately for each $\ell$.

We further define
\begin{equation*}
    \omega_r(J)
    :=
    \eta^{\sum_{\ell=1}^{r-1}\nu_\ell(J)},
    \qquad
    \eta:=\frac{14}{15}.
\end{equation*}
The quantity $\omega_r(J)$ captures the contraction
accumulated over the preceding $r-1$ blocks.
In particular, $\omega_1(J)=\omega_r(\emptyset)=1$.

We first state two lemmas concerning the backward
propagation of boundary conditions and the sum of
their contributions.
Their proofs are deferred to
Secs.~\ref{app:upper-backward}
and~\ref{app:upper-sum}, respectively.

\begin{lemma}[Backward contraction]
\label{lem:upper-B}
Let $t=4(r-1)\leq d$.
For every $J\subseteq E$ and
$\mathbf h\in\mathcal H_J$, we have
\begin{equation*}
    \|B_t^\top\mathbf h\|_1
    \leq
    \omega_r(J)\|K^{-1}\mathbf h\|_1.
\end{equation*}
\end{lemma}

\begin{lemma}[Boundary generating function]
\label{lem:upper-C}
For $r\geq1$, define the generating function
\begin{equation*}
    Z_r(x)
    :=
    \sum_{J\subseteq E}
    \omega_r(J)x^{|J|}.
\end{equation*}
There exists a constant $x_0>0$, independent
of $n$ and $r$, such that
\begin{equation*}
    Z_r(x)
    \leq
    \exp\left(2|E|x\eta^{r-1}\right),
    \qquad
    0\leq x\leq x_0.
\end{equation*}
\end{lemma}

A direct application of Lemma~\ref{lem:upper-B}
to $\mathbf h=\mathbf e_S\in\mathcal H_{\partial S}$
gives
\begin{equation*}
    \|B_t^\top\mathbf e_S\|_1
    \leq
    \omega_r(\partial S)
    \|K^{-1}\mathbf e_S\|_1
    =
    2^n\omega_r(\partial S).
\end{equation*}
The exponentially large prefactor prevents us
from obtaining the desired logarithmic-depth
bound through this estimate alone.

To avoid this prefactor, we introduce a projection
that imposes conditions only on the vertices
incident to a prescribed set of boundary edges.

For $S\in\mathcal S_*$ and
$\partial S\subseteq J\subseteq E$,
define the diagonal projection
\begin{equation}
\label{eq:upper-projection}
    \Pi_{S,J}\mathbf e_R
    :=
    \mathbf 1_{\{
        w(R)_{V_{\partial S}}=w(S)_{V_{\partial S}}
    \}}
    \mathbf 1_{\{J\subseteq\partial R\}}
    \mathbf e_R.
\end{equation}

The first condition fixes the bits at the
endpoints of the boundary edges of $S$.
The second condition requires the endpoints of
every edge in $J$ to disagree.
In particular,
\begin{equation*}
    \operatorname{ran}(\Pi_{S,J})
    \subseteq\mathcal H_J.
\end{equation*}

The following lemma shows that the cost of imposing
these conditions depends only on the number of
vertices incident to $J$.

\begin{lemma}[Local projection bound]
\label{lem:upper-D}
For every $S\in\mathcal S_*$ and
$\partial S\subseteq J\subseteq E$, we have
\begin{equation*}
    \|K^{-1}\Pi_{S,J}K\|_{1\to1}
    \leq3^{|V_J|}
    \leq9^{|J|}.
\end{equation*}
\end{lemma}

\begin{proof}
For any $R\subseteq V$, write
$R=A\sqcup T$, where $A=R\cap V_J$ and
$T=R\cap V_J^c$.
Since $V_{\partial S}\subseteq V_J$ and both
endpoints of every edge in $J$ belong to $V_J$,
\begin{equation*}
    w(R)_{V_{\partial S}}
    =
    w(A)_{V_{\partial S}},
    \qquad
    J\subseteq\partial R
    \Longleftrightarrow
    J\subseteq\partial A.
\end{equation*}
Thus, both conditions in
Eq.~\eqref{eq:upper-projection} depend only on
the bits in $V_J$.

For $C\subseteq V$, write
$K_C:=K_1^{\otimes|C|}$.
Grouping the tensor factors associated with
$V_J$ and $V_J^c$, we obtain
\begin{equation*}
    K=K_{V_J}\otimes K_{V_J^c},
    \qquad
    \Pi_{S,J}
    =\Pi_{S,J}^{(V_J)}\otimes I_{V_J^c},
\end{equation*}
where $\Pi_{S,J}^{(V_J)}$ denotes the diagonal
projection defined by the same conditions on $V_J$.

Using Eq.~\eqref{eq:pre-induced-norm},
multiplicativity under tensor products, and
$|V_J|\leq2|J|$, we obtain
\begin{align*}
    \|K^{-1}\Pi_{S,J}K\|_{1\to1}
    &=
    \left\|
        \left(
            K_{V_J}^{-1}\Pi_{S,J}^{(V_J)}K_{V_J}
        \right)
        \otimes I_{V_J^c}
    \right\|_{1\to1}
    \\
    &\leq
    \|K_{V_J}^{-1}\|_{1\to1}
    \|\Pi_{S,J}^{(V_J)}\|_{1\to1}
    \|K_{V_J}\|_{1\to1}
    \\
    &\leq
    2^{|V_J|}
    \left(\frac32\right)^{|V_J|}
    \tag*{(by Eq.~\eqref{eq:pre-gram-norm})}
    \\
    &=
    3^{|V_J|}
    \leq9^{|J|}.
    \tag*{\qedhere}
\end{align*}
\end{proof}

\subsection{From exact boundaries to boundary inclusion}
\label{app:upper-zeta}

Our starting point is the weighted sum in
Eq.~\eqref{eq:upper-forward-holder},
\begin{equation*}
    \sum_{S\in\mathcal S_*}
    p^{-|\partial S|}
    \|B_t^\top\mathbf e_S\|_1.
\end{equation*}

Fix a sufficiently large integer $p\geq2$ such that
\begin{equation}
\label{eq:upper-p}
    \frac{36}{p}\leq x_0,
    \qquad
    1+2^{-1/4}(p+4)\leq p.
\end{equation}
The first condition allows us to apply
Lemma~\ref{lem:upper-C}.
The second condition will control the additional
weights introduced by inclusion--exclusion.
Since $2^{-1/4}<1$, such a choice of $p$ is
independent of $n$ and $r$.

Throughout this subsection, a prime restricts the sum
over $S,J$ to pairs satisfying $S\in\mathcal S_*$
and $\partial S\subseteq J\subseteq E$.
Thus, for any summand $f(S,J)$,
\begin{equation*}
    \primedsum_{S,J}f(S,J)
    :=
    \sum_{S\in\mathcal S_*}
    \sum_{\partial S\subseteq J\subseteq E}
    f(S,J).
\end{equation*}

For fixed $S$, we group configurations $R$ by their exact
boundary $J$ while fixing their bits on $V_{\partial S}$.
Define
\begin{equation*}
    \mathbf v_{S,J}^{(0)}
    :=
    p^{-|J|}
    \sum_{\substack{
        R\subseteq V,\ \partial R=J\\
        w(R)_{V_{\partial S}}=w(S)_{V_{\partial S}}
    }}
    K(R,S)B_t^\top\mathbf e_R.
\end{equation*}
When $J=\partial S$,
Lemma~\ref{lem:boundary-symmetric-difference}
gives $\partial(R\triangle S)
=\partial R\triangle\partial S=\emptyset$.
Connectivity implies $R=S$ or $R=S^c$.
Since $\partial S\neq\emptyset$, the endpoint condition
excludes $S^c$.
Using $K(S,S)=1$, we obtain
\begin{align*}
    \sum_{S\in\mathcal S_*}
    p^{-|\partial S|}\|B_t^\top\mathbf e_S\|_1
    &=
    \sum_{S\in\mathcal S_*}
    \|\mathbf v_{S,\partial S}^{(0)}\|_1
    \\
    &\leq
    \primedsum_{S,J}
    \|\mathbf v_{S,J}^{(0)}\|_1.
\end{align*}

Summing over all supersets of $J$ replaces the exact
condition $\partial R=J$ by $J\subseteq\partial R$.
This is the zeta transform of
Eq.~\eqref{eq:pre-zeta-action}.
For $i=1,\ldots,p$, define
\begin{equation*}
    \mathbf v_{S,J}^{(i)}
    :=
    \sum_{J\subseteq J'\subseteq E}
    \mathbf v_{S,J'}^{(i-1)}.
\end{equation*}
For fixed $S$, every superset of $J$ still contains
$\partial S$.
We can therefore apply the zeta transform on this
interval of the Boolean lattice, giving
\begin{align}
    \mathbf v_{S,J}^{(i)}
    &=
    \sum_{J\subseteq J'\subseteq E}
    i^{|J'|-|J|}
    \mathbf v_{S,J'}^{(0)}
    \tag*{(by Lemma~\ref{lem:pre-zeta-power})}
    \\
    &=
    \sum_{J\subseteq J'\subseteq E}
    \frac{i^{|J'|-|J|}}{p^{|J'|}}
    \sum_{\substack{
        R\subseteq V,\ \partial R=J'\\
        w(R)_{V_{\partial S}}=w(S)_{V_{\partial S}}
    }}
    K(R,S)B_t^\top\mathbf e_R
    \notag\\
    &=
    \sum_{\substack{
        R\subseteq V,\ J\subseteq\partial R\\
        w(R)_{V_{\partial S}}=w(S)_{V_{\partial S}}
    }}
    \frac{i^{|\partial R|-|J|}}{p^{|\partial R|}}
    K(R,S)B_t^\top\mathbf e_R.
    \label{eq:upper-vi}
\end{align}

We apply the transform $p$ times because at $i=p$ the
scalar coefficient becomes independent of $R$.
The resulting sum is exactly the local projection
in Eq.~\eqref{eq:upper-projection},
\begin{align*}
    \mathbf v_{S,J}^{(p)}
    &=
    \sum_{\substack{
        R\subseteq V,\ J\subseteq\partial R\\
        w(R)_{V_{\partial S}}=w(S)_{V_{\partial S}}
    }}
    \frac{p^{|\partial R|-|J|}}{p^{|\partial R|}}
    K(R,S)B_t^\top\mathbf e_R
    \\
    &=
    p^{-|J|}B_t^\top
    \sum_{\substack{
        R\subseteq V,\ J\subseteq\partial R\\
        w(R)_{V_{\partial S}}=w(S)_{V_{\partial S}}
    }}
    K(R,S)\mathbf e_R
    \\
    &=
    p^{-|J|}B_t^\top\Pi_{S,J}K\mathbf e_S.
\end{align*}
Since $\Pi_{S,J}K\mathbf e_S\in\mathcal H_J$,
\begin{align*}
    \|\mathbf v_{S,J}^{(p)}\|_1
    &=
    p^{-|J|}
    \|B_t^\top\Pi_{S,J}K\mathbf e_S\|_1
    \\
    &\leq
    p^{-|J|}\omega_r(J)
    \|K^{-1}\Pi_{S,J}K\mathbf e_S\|_1
    \tag*{(by Lemma~\ref{lem:upper-B})}
    \\
    &\leq
    p^{-|J|}\omega_r(J)
    \|K^{-1}\Pi_{S,J}K\|_{1\to1}
    \\
    &\leq
    \left(\frac9p\right)^{|J|}\omega_r(J).
    \tag*{(by Lemma~\ref{lem:upper-D})}
\end{align*}

For fixed $J\ne\emptyset$, there are at most
$2^{|J|}-1$ nonempty boundaries contained in $J$.
Each determines at most two complementary
configurations.
Hence
\begin{equation*}
    |\{S\in\mathcal S_*:\partial S\subseteq J\}|
    \leq2(2^{|J|}-1)\leq4^{|J|}.
\end{equation*}
Summing the preceding estimate and using
$\omega_r(\emptyset)=1$, we obtain
\begin{align}
    \primedsum_{S,J}
    \|\mathbf v_{S,J}^{(p)}\|_1
    &\leq
    \sum_{\emptyset\ne J\subseteq E}
    \sum_{\substack{
        S\in\mathcal S_*\\
        \partial S\subseteq J
    }}
    \left(\frac9p\right)^{|J|}\omega_r(J)
    \notag\\
    &\leq
    \sum_{\emptyset\ne J\subseteq E}
    \left(\frac{36}{p}\right)^{|J|}
    \omega_r(J)
    \notag\\
    &=
    Z_r(36/p)-1.
    \label{eq:upper-end}
\end{align}

We now transfer this bound from $i=p$ back to $i=0$.
By inclusion--exclusion, Eq.~\eqref{eq:pre-inclusion},
\begin{equation*}
    \mathbf v_{S,J}^{(i-1)}
    =
    \sum_{J\subseteq J'\subseteq E}
    (-1)^{|J'|-|J|}
    \mathbf v_{S,J'}^{(i)}.
\end{equation*}
For fixed $S$ and $J'$, exactly $2^{|J'|-|\partial S|}$
sets $J$ satisfy $\partial S\subseteq J\subseteq J'$.
Counting these sets and then applying H\"older's inequality
with $\theta=1/2$ gives
\begin{align}
    \primedsum_{S,J}
    \|\mathbf v_{S,J}^{(i-1)}\|_1
    &\leq
    \primedsum_{S,J}
    \sum_{J\subseteq J'\subseteq E}
    \|\mathbf v_{S,J'}^{(i)}\|_1
    \notag\\
    &=
    \sum_{S\in\mathcal S_*}
    \sum_{\partial S\subseteq J'\subseteq E}
    \sum_{\partial S\subseteq J\subseteq J'}
    \|\mathbf v_{S,J'}^{(i)}\|_1
    \notag\\
    &=
    \primedsum_{S,J}
    2^{|J|-|\partial S|}
    \|\mathbf v_{S,J}^{(i)}\|_1
    \notag\\
    &=
    \primedsum_{S,J}
    \|\mathbf v_{S,J}^{(i)}\|_1^{1/2}
    \left(
        4^{|J|-|\partial S|}
        \|\mathbf v_{S,J}^{(i)}\|_1
    \right)^{1/2}
    \notag\\
    &\leq
    \left(
        \primedsum_{S,J}
        \|\mathbf v_{S,J}^{(i)}\|_1
    \right)^{1/2}
    \left(
        \primedsum_{S,J}
        4^{|J|-|\partial S|}
        \|\mathbf v_{S,J}^{(i)}\|_1
    \right)^{1/2}.
    \label{eq:upper-backstep}
\end{align}

The next lemma uses the decay of the Gram matrix
entries to control the extra weight in the second
factor.

\begin{lemma}[Weighted sum bound]
\label{lem:upper-weighted}
For every $i=1,\ldots,p$,
\begin{equation*}
    \primedsum_{S,J}
    4^{|J|-|\partial S|}
    \|\mathbf v_{S,J}^{(i)}\|_1
    \leq D_t.
\end{equation*}
\end{lemma}

\begin{proof}
In this proof, a double prime restricts the sum over
$R,S\in\mathcal S_*$ to pairs satisfying
$w(R)_{V_{\partial S}}=w(S)_{V_{\partial S}}$.
This condition implies $\partial S\subseteq\partial R$.
For fixed $R$, each nonempty $J\subseteq\partial R$
determines at most one such $S$ with $\partial S=J$.
Indeed, since $G$ is connected, two distinct configurations
with the same boundary are complements of each other
and cannot both agree with $R$ on $V_J$.

Using Eq.~\eqref{eq:upper-vi} and the fact that each vertex
of the square lattice has degree at most four, we obtain
\begin{align*}
    \primedsum_{S,J}
    4^{|J|-|\partial S|}
    \|\mathbf v_{S,J}^{(i)}\|_1
    &\leq
    \dprimedsum_{R,S}
    \frac{\|B_t^\top\mathbf e_R\|_1}
    {p^{|\partial R|}}
    K(R,S)
    \sum_{\partial S\subseteq J\subseteq\partial R}
    4^{|J|-|\partial S|}
    i^{|\partial R|-|J|}
    \\
    &=
    \dprimedsum_{R,S}
    \frac{\|B_t^\top\mathbf e_R\|_1}
    {p^{|\partial R|}}
    K(R,S)(i+4)^{|\partial R|-|\partial S|}
    \tag*{(by Lemma~\ref{lem:pre-zeta-product})}
    \\
    &\leq
    \dprimedsum_{R,S}
    \frac{\|B_t^\top\mathbf e_R\|_1}
    {p^{|\partial R|}}
    \bigl(2^{-1/4}(i+4)\bigr)^{|\partial R|-|\partial S|}
    \tag*{(by Lemma~\ref{lem:gram-bound})}
    \\
    &\leq
    \sum_{R\in\mathcal S_*}
    \frac{\|B_t^\top\mathbf e_R\|_1}
    {p^{|\partial R|}}
    \sum_{J\subseteq\partial R}
    \bigl(2^{-1/4}(i+4)\bigr)^{|\partial R|-|J|}
    \\
    &=
    \sum_{R\in\mathcal S_*}
    \|B_t^\top\mathbf e_R\|_1
    \left(
        \frac{1+2^{-1/4}(i+4)}{p}
    \right)^{|\partial R|}
    \\
    &\leq
    \sum_{R\in\mathcal S_*}
    \|B_t^\top\mathbf e_R\|_1
    \tag*{(by Eq.~\eqref{eq:upper-p} and $i\leq p$)}
    \\
    &=D_t.
    \tag*{\qedhere}
\end{align*}
\end{proof}

Substituting Lemma~\ref{lem:upper-weighted} into
Eq.~\eqref{eq:upper-backstep}, we find
\begin{equation*}
    \primedsum_{S,J}
    \|\mathbf v_{S,J}^{(i-1)}\|_1
    \leq
    D_t^{1/2}
    \left(
        \primedsum_{S,J}
        \|\mathbf v_{S,J}^{(i)}\|_1
    \right)^{1/2}.
\end{equation*}

Each substitution halves the exponent of the
remaining sum.
Starting from the original weighted sum,
we thus obtain
\begin{align}
    \sum_{S\in\mathcal S_*}
    p^{-|\partial S|}
    \|B_t^\top\mathbf e_S\|_1
    &\leq
    \primedsum_{S,J}
    \|\mathbf v_{S,J}^{(0)}\|_1
    \notag\\
    &\leq
    D_t^{1/2}
    \left(
        \primedsum_{S,J}
        \|\mathbf v_{S,J}^{(1)}\|_1
    \right)^{1/2}
    \notag\\
    &\leq
    D_t^{1/2+1/4}
    \left(
        \primedsum_{S,J}
        \|\mathbf v_{S,J}^{(2)}\|_1
    \right)^{1/4}
    \notag\\
    &\ \vdots
    \notag\\
    &\leq
    D_t^{\sum_{i=1}^p2^{-i}}
    \left(
        \primedsum_{S,J}
        \|\mathbf v_{S,J}^{(p)}\|_1
    \right)^{2^{-p}}
    \notag\\
    &\leq
    D_t^{1-2^{-p}}
    \bigl(Z_r(36/p)-1\bigr)^{2^{-p}}.
    \label{eq:upper-zeta-bound}
\end{align}
The last step uses Eq.~\eqref{eq:upper-end} and
$\sum_{i=1}^p2^{-i}=1-2^{-p}$.

\subsection{Exponential decay of the design error}
\label{app:upper-decay}

We are now ready to establish the desired
logarithmic-depth upper bound.

Combining Eqs.~\eqref{eq:upper-forward-holder}
and~\eqref{eq:upper-zeta-bound}, we obtain
\begin{align*}
    D_{t+4}
    &\leq
    D_t^{1-\tau}
    \left(
        \sum_{S\in\mathcal S_*}
        p^{-|\partial S|}
        \|B_t^\top\mathbf e_S\|_1
    \right)^\tau
    \\
    &\leq
    D_t^{1-\tau}
    \left[
        D_t^{1-2^{-p}}
        \left(Z_r(36/p)-1\right)^{2^{-p}}
    \right]^\tau
    \\
    &=
    D_t^{1-\tau2^{-p}}
    \left(Z_r(36/p)-1\right)^{\tau2^{-p}}.
\end{align*}

Let $\gamma:=\tau2^{-p}\in(0,1)$.
Since $36/p\leq x_0$ and $|E|\leq2n$,
\begin{align*}
    \log(1+D_{t+4})
    &\leq
    \log\left(
        1+D_t^{1-\gamma}
        (Z_r(36/p)-1)^\gamma
    \right)
    \\
    &\leq
    (1-\gamma)\log(1+D_t)
    +\gamma\log Z_r(36/p)
    \tag*{(by Eq.~\eqref{eq:pre-holder-log})}
    \\
    &\leq
    (1-\gamma)\log(1+D_t)
    +\frac{72\gamma}{p}|E|\eta^{r-1}
    \tag*{(by Lemma~\ref{lem:upper-C})}
    \\
    &\leq
    (1-\gamma)\log(1+D_t)
    +\frac{144\gamma}{p}n\eta^{r-1}.
\end{align*}

To apply Lemma~\ref{lem:pre-decay}, define
\begin{equation*}
    a_i:=\frac1n\log(1+D_{4i}),
    \qquad
    0\leq i\leq\lfloor d/4\rfloor,
\end{equation*}
and let
\begin{equation*}
    \alpha:=
    \max\left\{
        \log4,\frac{144\gamma}{p}
    \right\},
    \qquad
    \beta:=
    \max\{1-\gamma,\eta\}<1.
\end{equation*}

Since $D_0=(2^n-2)2^n$, the initial value satisfies
\begin{align*}
    a_0
    &=
    \frac1n\log\left(1+(2^n-2)2^n\right)
    \\
    &\leq\log4\\
    &\leq\alpha.
\end{align*}

Setting $i=r-1$ and using $t=4i$, we obtain
\begin{align*}
    a_{i+1}
    &\leq
    (1-\gamma)a_i
    +\frac{144\gamma}{p}\eta^i
    \\
    &\leq
    \beta a_i+\alpha\beta^i.
\end{align*}

Lemma~\ref{lem:pre-decay} therefore gives
\begin{equation*}
    a_i\leq C_0\rho^i,
    \qquad
    C_0:=\frac{2\alpha}{1-\beta},
    \qquad
    \rho:=\frac{1+\beta}{2}<1,
\end{equation*}
where both constants are independent of $n$ and $d$.

Finally, any remaining layers can only decrease
$D_t$.
Combining the above estimate with the relative
design error bound, we obtain
\begin{align*}
    \log(1+\epsilon_{\mathrm{des}})
    &\leq
    \log(1+2D_d)
    \tag*{(by Lemma~\ref{lem:upper-error})}
    \\
    &\leq
    2\log(1+D_d)
    \\
    &\leq
    2\log(1+D_{4\lfloor d/4\rfloor})
    \tag*{(by Eq.~\eqref{eq:upper-monotonicity})}
    \\
    &\leq
    2C_0n\rho^{\lfloor d/4\rfloor}
    \\
    &\leq
    c_0ne^{-c_1d},
\end{align*}
where $c_0:=2C_0/\rho$ and
$c_1:=\frac14\log(1/\rho)>0$.

This establishes Eq.~\eqref{eq:upper-main-bound}
for two-dimensional brickwork circuits and
therefore gives the desired depth bound
\begin{equation*}
    d=O\!\left(\log\frac{n}{\epsilon}\right).
\end{equation*}

Since the bound holds uniformly over every
ordering of the layers satisfying
Eq.~\eqref{eq:upper-block-condition}, it also
holds after averaging over an arbitrary
distribution supported on such orderings.
This follows from the linearity of the twirling
channel and the convexity of the inequalities
in Eq.~\eqref{eq:intro-design}.

\subsection{Tracing boundary edges backward through the circuit}
\label{app:upper-backward}

In this subsection, we prove Lemma~\ref{lem:upper-B}.
The main idea is to trace the boundary conditions
imposed by $\mathbf h$ backward through the circuit.
Sufficiently distant edges give rise to disjoint
regions, allowing us to combine their contraction
factors one at a time.

\begin{proof}[Proof of Lemma~\ref{lem:upper-B}]
Fix $J\subseteq E$ and $\mathbf h\in\mathcal H_J$.
Recall that $t=4(r-1)$.
Since $K$ is symmetric, we have
\begin{align*}
    B_t^\top\mathbf h
    &=
    K^{-1}L_1^\top\cdots L_t^\top\mathbf h
    \\
    &=
    L_1\cdots L_tK^{-1}\mathbf h.
    \tag*{(by Eq.~\eqref{eq:upper-adjoint})}
\end{align*}

Thus, the most recent layer acts first.
For $\ell=1,\ldots,r-1$, define
\begin{align*}
    Q_\ell
    &:=
    L_{t-4\ell+1}\cdots L_{t-4\ell+4},\\
    \mathbf v_0
    &:=
    K^{-1}\mathbf h,\\
    \mathbf v_\ell
    &:=
    Q_\ell\mathbf v_{\ell-1}.
\end{align*}
In particular, $\mathbf v_{r-1}=B_t^\top\mathbf h$.

It suffices to show that each backward block
satisfies
\begin{equation*}
    \|\mathbf v_\ell\|_1
    \leq
    \eta^{\nu_\ell(J)}
    \|\mathbf v_{\ell-1}\|_1.
\end{equation*}

Fix $\ell$ and consider any subset $P\subseteq J$
satisfying $d(e_1,e_2)>8\ell$ for all distinct
$e_1,e_2\in P$.
For each $e\in P$, define
\begin{equation*}
    C_{\ell-1}(e)
    :=
    \{i\in V:d(i,e)\leq4(\ell-1)\}.
\end{equation*}

These regions are connected and pairwise disjoint.
Indeed, each vertex in $C_{\ell-1}(e)$ can be
connected to an endpoint of $e$ along a shortest
path contained in the same region, and the two
endpoints are adjacent.
Furthermore, if a vertex $i$ belonged to both
$C_{\ell-1}(e_1)$ and $C_{\ell-1}(e_2)$, then
\begin{equation*}
    d(e_1,e_2)
    \leq d(i,e_1)+d(i,e_2)
    \leq8(\ell-1)
    <8\ell,
\end{equation*}
contradicting the separation condition.

\medskip
\noindent\textit{Propagation of boundary conditions.}
Fix $e\in P$ and write $C=C_{\ell-1}(e)$.
Suppose that an input configuration $R\subseteq V$
satisfies
\begin{equation*}
    w(R)_C\in\{\mathbf0_C,\mathbf1_C\}.
\end{equation*}

By Eq.~\eqref{eq:upper-local}, each output bit of
a gate is copied from one of its two input bits.
An unmatched bit remains unchanged.
A bit can therefore travel at most one edge
per layer.
Consequently, after $4(\ell-1)$ forward layers,
the bits at both endpoints of $e$ can only
originate from vertices in $C$.

Since all initial bits in $C$ agree, every
possible output configuration $S$ satisfies
$w(S)_e\in\{\mathbf0_e,\mathbf1_e\}$.
In particular, $e\notin\partial S$.
Since $e\in P\subseteq J$ and
$\mathbf h\in\mathcal H_J$, this implies
$[\mathbf h]_S=0$.

Using the definition of $\mathbf v_{\ell-1}$,
we therefore obtain
\begin{align}
    [K\mathbf v_{\ell-1}]_R
    &=
    \mathbf e_R^\top
    KL_{t-4(\ell-1)+1}\cdots L_tK^{-1}\mathbf h
    \notag\\
    &=
    \mathbf h^\top
    L_t\cdots L_{t-4(\ell-1)+1}\mathbf e_R
    \tag*{(by Eq.~\eqref{eq:upper-adjoint})}
    \\
    &=
    \sum_{\substack{
        S\subseteq V\\
        w(S)_e\in\{\mathbf0_e,\mathbf1_e\}
    }}
    [\mathbf h]_S
    \left(
        L_t\cdots L_{t-4(\ell-1)+1}
    \right)(S,R)
    \notag\\
    &=0.
    \label{eq:upper-cone}
\end{align}
For $\ell=1$, the product of transfer matrices
in this expression is understood to be the identity.

\medskip
\noindent\textit{Local cancellation.}
We next use Eq.~\eqref{eq:upper-cone} to bound
the total absolute weight of configurations
that are constant on $C$.

For any $D\in\{\emptyset,C\}$ and $T\subseteq C^c$,
the configuration $R=D\sqcup T$ satisfies
$w(R)_C\in\{\mathbf0_C,\mathbf1_C\}$.
Using Eq.~\eqref{eq:upper-cone} and
$K=K_C\otimes K_{C^c}$, we obtain
\begin{align*}
    0
    &=
    [K\mathbf v_{\ell-1}]_{D\sqcup T}
    \\
    &=
    \sum_{T'\subseteq C^c}
    \sum_{A\subseteq C}
    K_{C^c}(T,T')K_C(D,A)
    [\mathbf v_{\ell-1}]_{A\sqcup T'}
    \\
    &=
    \sum_{T'\subseteq C^c}
    K_{C^c}(T,T')
    \sum_{A\subseteq C}
    K_C(D,A)
    [\mathbf v_{\ell-1}]_{A\sqcup T'}.
\end{align*}

Since this equality holds for every $T\subseteq C^c$
and $K_{C^c}$ is invertible, the inner sum must
vanish for every $T'$.
Relabeling $T'$ as $T$, we obtain
\begin{equation*}
    \sum_{A\subseteq C}
    K_C(D,A)
    [\mathbf v_{\ell-1}]_{A\sqcup T}
    =0
\end{equation*}
for all $T\subseteq C^c$.

The diagonal entry $K_C(D,D)$ equals one,
whereas $K_C(D,A)=2^{-|D\triangle A|}\leq1/2$
whenever $A\neq D$.
Isolating the term $A=D$ gives
\begin{align*}
    |[\mathbf v_{\ell-1}]_{D\sqcup T}|
    &=
    \left|
        \sum_{\substack{A\subseteq C\\A\neq D}}
        K_C(D,A)
        [\mathbf v_{\ell-1}]_{A\sqcup T}
    \right|
    \\
    &\leq
    \sum_{\substack{A\subseteq C\\A\neq D}}
    K_C(D,A)
    |[\mathbf v_{\ell-1}]_{A\sqcup T}|
    \\
    &\leq
    \frac12
    \sum_{\substack{A\subseteq C\\A\neq D}}
    |[\mathbf v_{\ell-1}]_{A\sqcup T}|
    \\
    &=
    \frac12
    \left(
        \sum_{A\subseteq C}
        |[\mathbf v_{\ell-1}]_{A\sqcup T}|
        -
        |[\mathbf v_{\ell-1}]_{D\sqcup T}|
    \right).
\end{align*}

Rearranging and summing over $D\in\{\emptyset,C\}$
yields
\begin{align}
    |[\mathbf v_{\ell-1}]_T|
    +|[\mathbf v_{\ell-1}]_{C\sqcup T}|
    &=
    \sum_{D\in\{\emptyset,C\}}
    |[\mathbf v_{\ell-1}]_{D\sqcup T}|
    \notag\\
    &\leq
    \sum_{D\in\{\emptyset,C\}}
    \frac13
    \sum_{A\subseteq C}
    |[\mathbf v_{\ell-1}]_{A\sqcup T}|
    \notag\\
    &=
    \frac23
    \sum_{A\subseteq C}
    |[\mathbf v_{\ell-1}]_{A\sqcup T}|.
    \label{eq:upper-cancel}
\end{align}

In other words, even when the configuration outside
$C$ is fixed, at least one third of the absolute
weight lies on configurations that are nonconstant
on $C$.

\medskip
\noindent\textit{Contraction in one region.}
For each $e\in P$, with $C=C_{\ell-1}(e)$,
define
\begin{equation*}
    a_{\ell,e}(S)
    :=
    \begin{cases}
        1,
        &w(S)_C\in\{\mathbf0_C,\mathbf1_C\},\\[4pt]
        \dfrac45,
        &w(S)_C\notin\{\mathbf0_C,\mathbf1_C\}.
    \end{cases}
\end{equation*}

For every $T\subseteq C^c$, the two constant
configurations receive an additional weight
of $1/5$.
Consequently,
\begin{align}
    \sum_{A\subseteq C}
    a_{\ell,e}(A\sqcup T)
    |[\mathbf v_{\ell-1}]_{A\sqcup T}|
    &=
    \frac45
    \sum_{A\subseteq C}
    |[\mathbf v_{\ell-1}]_{A\sqcup T}|
    +
    \frac15
    \sum_{D\in\{\emptyset,C\}}
    |[\mathbf v_{\ell-1}]_{D\sqcup T}|
    \notag\\
    &\leq
    \left(
        \frac45+\frac15\cdot\frac23
    \right)
    \sum_{A\subseteq C}
    |[\mathbf v_{\ell-1}]_{A\sqcup T}|
    \tag*{(by Eq.~\eqref{eq:upper-cancel})}
    \\
    &=
    \eta
    \sum_{A\subseteq C}
    |[\mathbf v_{\ell-1}]_{A\sqcup T}|.
    \label{eq:upper-slice}
\end{align}

\medskip
\noindent\textit{Combining disjoint regions.}
Suppose that $w(S)_{C_{\ell-1}(e)}$ is nonconstant.
Since $C_{\ell-1}(e)$ is connected, there exists
an edge inside this region whose endpoints
initially disagree.

The reversed block still covers every edge.
By the time the gate acting on this internal edge
has been applied, at least one bit inside the
region must have changed.

The regions $C_{\ell-1}(e)$ are pairwise disjoint,
and each disagreement transition changes exactly
one bit.
Consequently, the number $m$ of such transitions
along any path satisfies
\begin{equation*}
    m\geq
    \sum_{e\in P}
    \mathbf 1_{\{
        w(S)_{C_{\ell-1}(e)}
        \notin
        \{\mathbf0_{C_{\ell-1}(e)},
        \mathbf1_{C_{\ell-1}(e)}\}
    \}}.
\end{equation*}
Using the path representation in
Eq.~\eqref{eq:upper-path}, we obtain
\begin{equation}
\label{eq:upper-product-factor}
    \|Q_\ell\mathbf e_S\|_1
    =
    \mathbb E\left[
        \left(\frac45\right)^m
    \right]
    \leq
    \prod_{e\in P}a_{\ell,e}(S).
\end{equation}

We next apply Eq.~\eqref{eq:upper-slice}
successively to the disjoint regions.
Fix $e\in P$ and write $C=C_{\ell-1}(e)$.
For $S=A\sqcup T$, where $A\subseteq C$ and
$T\subseteq C^c$, disjointness implies
\begin{equation*}
    a_{\ell,f}(A\sqcup T)
    =
    a_{\ell,f}(T)
    \qquad
    \text{for all }f\in P\setminus\{e\}.
\end{equation*}

We can therefore take all other factors outside
the sum over $A$ and apply
Eq.~\eqref{eq:upper-slice},
\begin{align}
    \sum_{S\subseteq V}
    |[\mathbf v_{\ell-1}]_S|
    \prod_{f\in P}a_{\ell,f}(S)
    &=
    \sum_{T\subseteq C^c}
    \left(
        \prod_{f\in P\setminus\{e\}}
        a_{\ell,f}(T)
    \right)
    \sum_{A\subseteq C}
    a_{\ell,e}(A\sqcup T)
    |[\mathbf v_{\ell-1}]_{A\sqcup T}|
    \notag\\
    &\leq
    \eta
    \sum_{T\subseteq C^c}
    \left(
        \prod_{f\in P\setminus\{e\}}
        a_{\ell,f}(T)
    \right)
    \sum_{A\subseteq C}
    |[\mathbf v_{\ell-1}]_{A\sqcup T}|
    \notag\\
    &=
    \eta
    \sum_{S\subseteq V}
    |[\mathbf v_{\ell-1}]_S|
    \prod_{f\in P\setminus\{e\}}
    a_{\ell,f}(S).
    \label{eq:upper-remove-factor}
\end{align}

Removing these factors one at a time yields
\begin{align*}
    \|\mathbf v_\ell\|_1
    &=
    \|Q_\ell\mathbf v_{\ell-1}\|_1
    \\
    &\leq
    \sum_{S\subseteq V}
    |[\mathbf v_{\ell-1}]_S|
    \|Q_\ell\mathbf e_S\|_1
    \\
    &\leq
    \sum_{S\subseteq V}
    |[\mathbf v_{\ell-1}]_S|
    \prod_{e\in P}a_{\ell,e}(S)
    \tag*{(by Eq.~\eqref{eq:upper-product-factor})}
    \\
    &\leq
    \eta^{|P|}
    \sum_{S\subseteq V}
    |[\mathbf v_{\ell-1}]_S|
    \tag*{(by repeated use of Eq.~\eqref{eq:upper-remove-factor})}
    \\
    &=
    \eta^{|P|}
    \|\mathbf v_{\ell-1}\|_1.
\end{align*}
This argument requires no statistical independence
between the different regions.

\medskip
\noindent\textit{Accumulated contraction.}
The preceding estimate holds for every subset
$P\subseteq J$ satisfying the separation condition.
Since $0<\eta<1$, maximizing $|P|$ separately
at each $\ell$ gives
\begin{equation*}
    \|\mathbf v_\ell\|_1
    \leq
    \eta^{\nu_\ell(J)}
    \|\mathbf v_{\ell-1}\|_1.
\end{equation*}

Finally, iterating this inequality over the
preceding $r-1$ blocks, we obtain
\begin{align*}
    \|B_t^\top\mathbf h\|_1
    &=
    \|\mathbf v_{r-1}\|_1
    \\
    &\leq
    \left(
        \prod_{\ell=1}^{r-1}
        \eta^{\nu_\ell(J)}
    \right)
    \|\mathbf v_0\|_1
    \\
    &=
    \eta^{\sum_{\ell=1}^{r-1}\nu_\ell(J)}
    \|K^{-1}\mathbf h\|_1
    \\
    &=
    \omega_r(J)\|K^{-1}\mathbf h\|_1.
    \tag*{\qedhere}
\end{align*}
\end{proof}

\subsection{Summing over boundary edge sets}
\label{app:upper-sum}

In this subsection, we prove Lemma~\ref{lem:upper-C}.
The backward contraction factor $\omega_r(J)$
depends on the spatial distribution of the edges
in $J$.
We control the sum of these factors by examining
how $\omega_r(J)$ changes when one additional
edge is included.

\begin{proof}[Proof of Lemma~\ref{lem:upper-C}]
Fix $J\subseteq E$ and an edge $e\in E\setminus J$.
We first compare the packing numbers
$\nu_\ell(J)$ and $\nu_\ell(J\sqcup\{e\})$.

Every admissible subset of $J$ remains admissible
in $J\sqcup\{e\}$.
If $d(e,J)>8\ell$, we can additionally include
$e$ in any maximizing subset of $J$.
Conversely, removing $e$ from an admissible subset
of $J\sqcup\{e\}$ reduces its size by at most one.

It follows that
\begin{equation}
\label{eq:upper-packing-difference}
    \mathbf 1_{\{d(e,J)>8\ell\}}
    \leq
    \nu_\ell(J\sqcup\{e\})-\nu_\ell(J)
    \leq1.
\end{equation}

\medskip
\noindent\textit{Effect of adding one edge.}
The indices $\ell\in\{1,\ldots,r-1\}$ satisfying
$d(e,J)>8\ell$ form an initial segment of length
$k$, possibly zero.
Consequently, $d(e,J)\leq8\ell$ holds exactly
when $\ell>k$.
For $J=\emptyset$, the convention
$d(e,\emptyset)=\infty$ gives $k=r-1$.

Moreover, if $d(e,J)\leq8\ell$, then there
exists at least one edge $f\in J$ satisfying
$d(e,f)\leq8\ell$.
Hence,
\begin{equation*}
    \mathbf 1_{\{d(e,J)\leq8\ell\}}
    \leq
    \sum_{f\in J}
    \mathbf 1_{\{d(e,f)\leq8\ell\}}.
\end{equation*}

Combining these observations with $0<\eta<1$,
we obtain
\begin{align}
    \frac{\omega_r(J\sqcup\{e\})}{\omega_r(J)}
    &=
    \eta^{\sum_{\ell=1}^{r-1}
    \left(
        \nu_\ell(J\sqcup\{e\})-\nu_\ell(J)
    \right)}
    \notag\\
    &\leq
    \eta^{\sum_{\ell=1}^{r-1}
    \mathbf 1_{\{d(e,J)>8\ell\}}}
    \tag*{(by Eq.~\eqref{eq:upper-packing-difference})}
    \\
    &=
    \eta^k
    \notag\\
    &=
    \eta^{r-1}
    +
    \sum_{\ell=k+1}^{r-1}
    \left(\eta^{\ell-1}-\eta^\ell\right)
    \notag\\
    &=
    \eta^{r-1}
    +(1-\eta)
    \sum_{\ell=1}^{r-1}
    \eta^{\ell-1}
    \mathbf 1_{\{d(e,J)\leq8\ell\}}
    \notag\\
    &\leq
    \eta^{r-1}
    +(1-\eta)
    \sum_{\ell=1}^{r-1}
    \eta^{\ell-1}
    \sum_{f\in J}
    \mathbf 1_{\{d(e,f)\leq8\ell\}}.
    \label{eq:upper-add-edge}
\end{align}

\medskip
\noindent\textit{Counting nearby edges.}
For a fixed edge $f\in E$, every edge $e$
satisfying $d(e,f)\leq8\ell$ has an endpoint
within distance $8\ell$ of at least one
endpoint of $f$.

On a square lattice, a ball of radius $8\ell$
contains at most $(16\ell+1)^2$ vertices.
Since each vertex has degree at most four,
\begin{align}
    \sum_{e\in E}
    \mathbf 1_{\{d(e,f)\leq8\ell\}}
    &\leq
    \sum_{i\in f}
    \sum_{\substack{
        j\in V\\
        d(i,j)\leq8\ell
    }}
    \deg_G(j)
    \notag\\
    &\leq
    8(16\ell+1)^2.
    \label{eq:upper-edge-growth}
\end{align}

The number of nearby edges grows at most
quadratically, whereas $\eta^{\ell-1}$ decays
exponentially.
Thus, the constant
\begin{equation*}
    M:=
    8(1-\eta)
    \sum_{\ell=1}^{\infty}
    \eta^{\ell-1}(16\ell+1)^2
\end{equation*}
is finite and independent of both $n$ and $r$.

Summing Eq.~\eqref{eq:upper-add-edge} over
all $e\in E\setminus J$, we obtain
\begin{align*}
    \sum_{e\in E\setminus J}
    \frac{\omega_r(J\sqcup\{e\})}{\omega_r(J)}
    &\leq
    |E|\eta^{r-1}
    +(1-\eta)
    \sum_{\ell=1}^{r-1}
    \eta^{\ell-1}
    \sum_{f\in J}
    \sum_{e\in E}
    \mathbf 1_{\{d(e,f)\leq8\ell\}}
    \\
    &\leq
    |E|\eta^{r-1}
    +8|J|(1-\eta)
    \sum_{\ell=1}^{\infty}
    \eta^{\ell-1}(16\ell+1)^2
    \tag*{(by Eq.~\eqref{eq:upper-edge-growth})}
    \\
    &=
    |E|\eta^{r-1}+M|J|.
\end{align*}

Multiplying both sides by $\omega_r(J)$ yields
\begin{equation}
\label{eq:upper-sum-edges}
    \sum_{e\in E\setminus J}
    \omega_r(J\sqcup\{e\})
    \leq
    \left(
        |E|\eta^{r-1}+M|J|
    \right)\omega_r(J).
\end{equation}

\medskip
\noindent\textit{Differential inequality.}
We now use Eq.~\eqref{eq:upper-sum-edges}
to bound the generating function $Z_r(x)$.

Every nonempty subset $J'\subseteq E$ can be
written as $J'=J\sqcup\{e\}$ in exactly $|J'|$
ways, corresponding to the choice of the added
edge $e\in J'$.
This multiplicity is precisely the factor obtained
by differentiating $x^{|J'|}$.
Therefore, by double counting,
\begin{align*}
    Z_r'(x)
    &=
    \sum_{\emptyset\neq J'\subseteq E}
    |J'|x^{|J'|-1}\omega_r(J')
    \\
    &=
    \sum_{J\subseteq E}
    x^{|J|}
    \sum_{e\in E\setminus J}
    \omega_r(J\sqcup\{e\})
    \\
    &\leq
    \sum_{J\subseteq E}
    x^{|J|}
    \left(
        |E|\eta^{r-1}+M|J|
    \right)\omega_r(J)
    \tag*{(by Eq.~\eqref{eq:upper-sum-edges})}
    \\
    &=
    |E|\eta^{r-1}Z_r(x)
    +MxZ_r'(x).
\end{align*}

Choosing $x_0:=1/(2M)$, we have
$1-Mx\geq1/2$ for every $0\leq x\leq x_0$.
Since $Z_r(x)\geq Z_r(0)=1$, the preceding
differential inequality implies
\begin{align*}
    \log Z_r(x)
    &=
    \int_0^x
    \frac{Z_r'(s)}{Z_r(s)}\,ds
    \\
    &\leq
    \int_0^x
    \frac{|E|\eta^{r-1}}{1-Ms}\,ds
    \\
    &\leq
    2|E|x\eta^{r-1}.
\end{align*}

Exponentiating both sides gives
\begin{equation*}
    Z_r(x)
    \leq
    \exp\left(2|E|x\eta^{r-1}\right),
\end{equation*}
which completes the proof.
\end{proof}
\subsection{Extension to graphs with polynomial growth}
\label{app:upper-generalization}

Although the preceding proof focuses on
two-dimensional square lattices, the argument
extends naturally to a broader class of
interaction graphs.

Consider a family of connected graphs $G=(V,E)$
with polynomial growth.
Specifically, suppose that there exist constants
$A,\delta>0$, independent of $n$, such that
\begin{equation}
\label{eq:upper-polynomial-growth}
    |\{j\in V:d(i,j)\leq R\}|
    \leq A(1+R)^\delta
\end{equation}
for every $i\in V$ and $R\geq0$.

Suppose that each layer corresponds to a
matching in $G$ and that the circuit consists
of blocks of at most $w$ layers, where $w$
is independent of $n$.
We require every block to cover all edges
of the same graph $G$.
For convenience, shorter blocks may be padded
with empty layers.

Since each qubit participates in at most one
two-qubit gate per layer, we have
\begin{equation*}
    \texttt{deg}(G)\leq w,
    \qquad
    |E|\leq\frac{wn}{2}.
\end{equation*}

The forward contraction in
Lemma~\ref{lem:upper-forward} therefore holds
with $\lambda=w^{-1}\log(5/4)$.
Similarly, the proof of
Lemma~\ref{lem:upper-B} remains valid upon
replacing the light cone radius $4(\ell-1)$
by $w(\ell-1)$ and the separation condition
$d(e_1,e_2)>8\ell$ by
$d(e_1,e_2)>2w\ell$.
The contraction factor $\eta=14/15$
remains unchanged.

The polynomial growth assumption enters
the proof of Lemma~\ref{lem:upper-C} when
counting the number of nearby edges.
Indeed, Eq.~\eqref{eq:upper-edge-growth}
is replaced by
\begin{align*}
    \sum_{e\in E}
    \mathbf 1_{\{d(e,f)\leq2w\ell\}}
    &\leq
    \sum_{i\in f}
    \sum_{\substack{
        j\in V\\
        d(i,j)\leq2w\ell
    }}
    \deg_G(j)
    \\
    &\leq
    2wA(1+2w\ell)^\delta.
\end{align*}
Consequently, the corresponding constant
\begin{equation*}
    M:=
    2wA(1-\eta)
    \sum_{\ell=1}^{\infty}
    \eta^{\ell-1}(1+2w\ell)^\delta
\end{equation*}
remains finite and independent of $n$ and $r$,
since the exponential decay of
$\eta^{\ell-1}$ dominates the polynomial
growth of the number of nearby edges.
The remainder of the proof of
Lemma~\ref{lem:upper-C} is unchanged.

Finally, by Lemma~\ref{lem:gram-bound},
the conditions on $p$ in
Eq.~\eqref{eq:upper-p} become
\begin{equation*}
    \frac{36}{p}\leq x_0,
    \qquad
    1+2^{-1/w}(p+4)\leq p.
\end{equation*}
Since $2^{-1/w}<1$, a sufficiently large
constant $p$ satisfying both conditions
always exists.

The remaining arguments apply without
modification, yielding
\begin{equation}
    \log(1+\epsilon_{\mathrm{des}})
    \leq c_0ne^{-c_1d},
\end{equation}
where $c_0,c_1>0$ depend only on
$A$, $\delta$, and $w$.
Thus, a circuit depth of
$O(\log(n/\epsilon))$ suffices to form
a relative-error $\epsilon$-approximate
unitary $2$-design.

In particular, a $\delta$-dimensional
hypercubic lattice with open boundaries
satisfies
\begin{equation*}
    |\{j\in V:d(i,j)\leq R\}|
    \leq(2R+1)^\delta.
\end{equation*}
Moreover, separating the even and odd bonds
along each spatial direction yields a
decomposition into $2\delta$ matchings.
Our logarithmic-depth upper bound therefore
extends to brickwork circuits in any fixed
spatial dimension.

\subsection{{Anticoncentration for independent uniform perfect matchings}}
\label{app:uniform-matchings}
{
Although the complete graph does not satisfy the uniform polynomial
growth condition of the preceding subsection, the biased random walk
representation of Appendix~\ref{sec:preliminaries} allows us to establish
logarithmic-depth anticoncentration directly for independent uniform
perfect matchings.
The key observation is that in this architecture, proposed by
Dalzell et al.~\cite{dalzell2022random}, a random matching typically
pairs a constant fraction of the smaller of the two sets $S$ and
$V\setminus S$ with the other set.

\begin{proposition}[Uniform perfect matchings]
\label{prop:uniform-matchings}
Let $n$ be even. In each layer $t$, draw a perfect matching $M_t$
of $V$ independently and uniformly at random and apply independent
Haar-random two-qubit gates to its pairs. For a circuit of depth $d$,
let $Z$ be the mean collision probability in Eq.~\eqref{eq:main-collision},
where the average includes the matchings. Then, for every $d\geq 1$,
\begin{equation}
\label{eq:uniform-matching-collision}
    Z_{\mathrm H}\leq Z,
    \qquad
    \log(2^n Z)\leq \log 2+n\log(4/3)(1-a)^d,
    \qquad
    a:=\frac{\log(10/9)}{2\log 2}.
\end{equation}
In particular, $Z\leq 2Z_{\mathrm H}$ for $d\geq C\log n$
with a universal constant $C>0$.
\end{proposition}
\begin{proof}
Recall that $S_k$ denotes the random subset after $k$ gates
in the walk of Eq.~\eqref{eq:pre-chain}.
Since each layer contains $n/2$ gates, we define
\begin{equation*}
    s_t:=|S_{tn/2}|,
    \qquad
    m_t:=\min\{s_t,n-s_t\}.
\end{equation*}
By Eqs.~\eqref{eq:pre-initial-distribution} and~\eqref{eq:pre-collision},
\begin{equation*}
    \mathbb E\!\left[2^{s_0}\right]=\left(\frac43\right)^n,
    \qquad
    2^n Z=\mathbb E\!\left[2^{s_d}\right].
\end{equation*}

Each edge in $M_{t+1}\cap\partial S_{tn/2}$ changes the subset size
by $-1$ or $+1$ with probabilities $4/5$ and $1/5$, respectively.
Thus each crossing multiplies the conditional mean of $2^{|S_k|}$
by $4/5$ and preserves that of $4^{|S_k|}$. In particular,
\begin{equation*}
    \mathbb E\!\left[4^{s_t}\right]
    =\mathbb E\!\left[4^{s_0}\right]=2^n
    \qquad\text{for all }t.
\end{equation*}
Taking expectations in $(2^{s_d}-1)(2^n-2^{s_d})\geq0$ therefore gives
\begin{equation*}
    Z=2^{-n}\mathbb E\!\left[2^{s_d}\right]
    \geq \frac{2}{2^n+1}=Z_{\mathrm H}.
\end{equation*}

To expose $M_{t+1}$, repeatedly choose an unmatched vertex from
the initially smaller set and reveal its partner. At least
$\lceil m_t/2\rceil$ such steps are needed. At each step the other
set has at least as many unmatched vertices, so the conditional
probability of crossing the cut is at least $1/2$. Each step therefore
contributes a conditional mean factor of at most $(1+4/5)/2=9/10$.
It follows that
\begin{align*}
    \mathbb E\!\left[2^{s_{t+1}}\right]
    &\leq \mathbb E\!\left[2^{s_t}\left(\frac9{10}\right)^{m_t/2}\right] \\
    &=\mathbb E\!\left[2^{(1-a)s_t}2^{a(s_t-m_t)}\right].
\end{align*}
By the definition of $m_t$,
\begin{equation*}
    \mathbb E\!\left[2^{s_t-m_t}\right]
    \leq 1+2^{-n}\mathbb E\!\left[4^{s_t}\right]=2.
\end{equation*}
H\"older's inequality in Eq.~\eqref{eq:pre-holder} now gives
\begin{align*}
    \mathbb E\!\left[2^{s_{t+1}}\right]
    &\leq \left(\mathbb E\!\left[2^{s_t}\right]\right)^{1-a}
    \left(\mathbb E\!\left[2^{s_t-m_t}\right]\right)^a \\
    &\leq \left(\mathbb E\!\left[2^{s_t}\right]\right)^{1-a}2^a.
\end{align*}
Taking logarithms and iterating, we obtain
\begin{align*}
    \log(2^n Z)
    &\leq \log 2+(1-a)^d\left(n\log(4/3)-\log 2\right) \\
    &\leq \log 2+n\log(4/3)(1-a)^d.
    \tag*{\qedhere}
\end{align*}
\end{proof}
}

\section{Proof of the lower bound}
\label{app:lower-bound}

In this section, we prove
Theorem~\ref{thm:lower-bound} by first establishing
a lower bound on the expected number of two-qubit
gates required to form a relative-error approximate
unitary $2$-design and subsequently deriving
the corresponding lower bound on the expected
circuit depth.

We begin with the following necessary condition
for relative-error approximate unitary $2$-designs.

\begin{lemma}[Collision probability bound~\cite{belkin2025apparent}]
\label{lem:collision-design}
    Let $\mathcal E$ be a relative-error
    $\epsilon_{\mathrm{des}}$-approximate unitary $2$-design
    on $n$ qubits.
    Then, the mean collision probability $Z$
    defined in Definition~\ref{def:pre-collision}
    satisfies
    \begin{equation}
    \label{eq:lower-design-condition}
        \frac{Z}{Z_{\mathrm H}}-1
        \leq\epsilon_{\mathrm{des}},
    \end{equation}
    where $Z_{\mathrm H}=2/(2^n+1)$.
\end{lemma}

By Lemma~\ref{lem:collision-design},
it suffices to establish a lower bound on
the excess collision probability
$Z/Z_{\mathrm H}-1$. For a random circuit consisting of $k$
independent Haar-random two-qubit gates,
the existing anticoncentration bound
(Theorem~4 of Ref.~\cite{dalzell2022random})
gives
\begin{equation}
\label{eq:previous-collision-bound}
    \frac{Z}{Z_{\mathrm H}}
    \geq
    \frac12
    \exp\left(
    \frac{\log 2}{3}n5^{-2k/n}
    \right).
\end{equation}
Combining Eqs.~\eqref{eq:lower-design-condition}
and~\eqref{eq:previous-collision-bound}, we obtain
\begin{equation}
\label{eq:previous-gate-bound}
    \frac{\log 2}{3}n5^{-2k/n}
    \leq
    \log(2(1+\epsilon_{\mathrm{des}})).
\end{equation}
This implies a gate count lower bound of
$k=\Omega(n\log n)$.
Since each layer contains at most $n/2$
two-qubit gates, we have $k\leq nd/2$,
which immediately yields a depth lower bound
of $d=\Omega(\log n)$. However, Eq.~\eqref{eq:previous-gate-bound}
alone does not establish the logarithmic
dependence on $1/\epsilon_{\mathrm{des}}$, since
$\log(2(1+\epsilon_{\mathrm{des}}))$ approaches $\log 2$
as $\epsilon_{\mathrm{des}}\to0$.

Precision-dependent lower bounds have been established
for one-dimensional brickwork circuits and sequential
all-to-all circuits~\cite{li2026unstructured}.
The proofs in Sec.~8.2 of that work rely on how
the interacting qubit pairs are chosen in each model.
In one dimension, the proof tracks the motion of
a single domain wall under alternating layers of
nearest-neighbor gates.
In the sequential all-to-all model, the proof uses
the fact that each pair is chosen independently
and uniformly at random to estimate the number
of qubits that have yet to participate in a gate.

To obtain a lower bound that holds regardless of
how the interacting qubit pairs are chosen,
we directly analyze the excess collision probability
$Z/Z_{\mathrm H}-1$.
Building on the biased random walk representation
of Ref.~\cite{dalzell2022random}, we track the
evolution of local swap probabilities.

Let $k$ and $d$ denote the number of two-qubit
gates and the depth of a sampled circuit,
respectively.
Both quantities may vary across circuit realizations.
For $n\geq3$, we establish
\begin{equation}
\label{eq:improved-collision-bound}
    \frac{Z}{Z_{\mathrm H}}-1
    \geq
    \frac{n}{18}5^{-2\mathbb E[k]/n}.
\end{equation}

We first derive this bound for an arbitrary
fixed pairing schedule.
The convexity of the exponential function then
allows us to extend the bound to arbitrary
distributions over pairing schedules using
Jensen's inequality.

Combining Eqs.~\eqref{eq:lower-design-condition}
and~\eqref{eq:improved-collision-bound}
yields
\begin{align*}
    \mathbb E[k]
    &=
    \Omega\!\left(n\log\frac{n}{\epsilon_{\mathrm{des}}}\right),\\
    \mathbb E[d]
    &=
    \Omega\!\left(\log\frac{n}{\epsilon_{\mathrm{des}}}\right).
\end{align*}

In what follows, we prove
Eq.~\eqref{eq:improved-collision-bound}.

\subsection{Properties of the biased random walk}
\label{app:lower-walk}

Fix a sequence of $k$ interacting pairs on
$n\geq3$ qubits.
For now, all probabilities and expectations,
including the mean collision probability $Z$,
are conditional on this sequence.

Let $S_t\subseteq V$ denote the random subset
after $t$ gates, with $0\leq t\leq k$.
Initially, each qubit belongs to $S_0$
independently with probability $1/3$.
At each step, the random walk evolves according
to Eq.~\eqref{eq:pre-chain}.

We first establish a symmetry between the
probabilities of a subset and its complement.

\begin{lemma}[Complement symmetry]
\label{lem:lower-complement}
For every $S\subseteq V$,
\begin{equation}
\label{eq:lower-complement}
    \Pr(S_t=S^c)
    =
    2^{2|S|-n}\Pr(S_t=S).
\end{equation}
\end{lemma}

\begin{proof}
For each realization of the input and the circuit,
the two copies are in the same pure state.
Hence, the global swap satisfies $F\rho_t=\rho_t$.

Using Eqs.~\eqref{eq:pre-normalized-swap}
and~\eqref{eq:pre-probability-state} together
with $FF_S=F_{S^c}$, we obtain
\begin{align*}
    4^n\rho_t
    &=
    \sum_{S\subseteq V}
    2^{|S|}\Pr(S_t=S)F_S,
    \\
    4^nF\rho_t
    &=
    \sum_{S\subseteq V}
    2^{|S|}\Pr(S_t=S)F_{S^c}.
\end{align*}
The partial swap operators are linearly
independent since their Gram matrix in
Eq.~\eqref{eq:pre-gram} is invertible.
Comparing the coefficients of $F_{S^c}$ gives
\begin{equation*}
    2^{n-|S|}\Pr(S_t=S^c)
    =
    2^{|S|}\Pr(S_t=S),
\end{equation*}
which proves Eq.~\eqref{eq:lower-complement}.

Summing over all $S\subseteq V$ also yields
\begin{equation}
\label{eq:lower-moment}
\begin{aligned}
    \mathbb E\!\left[4^{|S_t|}\right]
    &=
    \sum_{S\subseteq V}
    4^{|S|}\Pr(S_t=S)
    \\
    &=
    2^n\sum_{S\subseteq V}\Pr(S_t=S^c)
    \\
    &=2^n.
\end{aligned}
\end{equation}
\end{proof}

We use this symmetry to compare the probabilities
that all or none of the qubits in a given set
belong to $S_t$.

\begin{lemma}[Subset probabilities]
\label{lem:lower-subset}
For every $A\subseteq V$,
\begin{equation}
\label{eq:lower-subset}
    \Pr(A\subseteq S_t)
    \geq
    2^{-n}\Pr(A\cap S_t=\emptyset).
\end{equation}
In particular, for every $i\in V$,
\begin{equation}
\label{eq:lower-endpoints}
    \Pr(S_t=V)
    \leq
    \frac{1}{2^n+1}
    \leq
    \Pr(i\in S_t).
\end{equation}
\end{lemma}

\begin{proof}
By Lemma~\ref{lem:lower-complement},
\begin{align*}
    \Pr(A\subseteq S_t)
    &=
    \sum_{S\subseteq V\setminus A}
    \Pr(S_t=S^c)
    \\
    &=
    \sum_{S\subseteq V\setminus A}
    2^{2|S|-n}\Pr(S_t=S)
    \\
    &\geq
    2^{-n}
    \sum_{S\subseteq V\setminus A}
    \Pr(S_t=S)
    \\
    &=
    2^{-n}\Pr(A\cap S_t=\emptyset).
\end{align*}

Taking $A=\{i\}$ in Eq.~\eqref{eq:lower-subset},
we obtain
\begin{align*}
    \Pr(i\in S_t)
    &\geq
    2^{-n}\Pr(i\notin S_t)
    \\
    &=
    2^{-n}\left(1-\Pr(i\in S_t)\right).
\end{align*}
Rearranging gives
\begin{equation*}
    \Pr(i\in S_t)
    \geq\frac{1}{2^n+1}.
\end{equation*}

Similarly, taking $S=\emptyset$ in
Eq.~\eqref{eq:lower-complement} gives
\begin{align*}
    \Pr(S_t=V)
    &=
    2^{-n}\Pr(S_t=\emptyset)
    \\
    &\leq
    2^{-n}\left(1-\Pr(S_t=V)\right),
\end{align*}
which implies
\begin{equation*}
    \Pr(S_t=V)
    \leq\frac{1}{2^n+1}.
\end{equation*}
\end{proof}

Finally, we recall the following probabilistic
representation of the excess collision
probability.

\begin{lemma}[Excess collision probability~\cite{heinrich2026anticoncentration}]
\label{lem:lower-excess}
After $k$ gates, the mean collision probability
satisfies
\begin{equation}
\label{eq:lower-excess}
    \frac{Z}{Z_{\mathrm H}}-1
    =
    \frac12\mathbb E\!\left[
    \left(2^{|S_k|}-1\right)
    \left(1-\frac{2^{|S_k|}}{2^n}\right)
    \right].
\end{equation}
\end{lemma}

\subsection{Gate count and depth lower bounds}
\label{app:lower-proof}

%
%
{To bound the excess collision probability in
Eq.~\eqref{eq:lower-excess}, we track how far the probability
that each qubit belongs to $S_k$ lies above its Haar value.}
For each $i\in V$, define
\begin{equation}
\label{eq:lower-local-deviation}
    u_i^{(k)}
    :=
    \Pr(i\in S_k)-\frac{1}{2^n+1}.
\end{equation}
The second term follows from the Haar-averaged
two-copy state in Eq.~\eqref{eq:pre-pure}, which
can be expressed as
\begin{equation}
    \frac{I+F}{2^n(2^n+1)}
    =
    \frac{2^n}{2^n+1}\widehat F_{\emptyset}
    +
    \frac{1}{2^n+1}\widehat F_V.
\end{equation}
Thus, under the Haar distribution, each qubit
belongs to the random subset with probability
$1/(2^n+1)$.

{
The local deviation $u_i^{(k)}$ has a direct interpretation in terms of
single-qubit purity. For the random product input used above, let $P_i$
denote the mean purity of qubit $i$ after $k$ gates and $P_{i,\mathrm H}$
its Haar counterpart. Since $\operatorname{Tr}(F_{\{i\}}\widehat F_S)$
equals $2$ for $i\in S$ and $1/2$ otherwise, we have
\begin{equation*}
    P_i-P_{i,\mathrm H}=\frac32 u_i^{(k)}.
\end{equation*}
}

We first relate these local deviations to the
excess collision probability.

\begin{lemma}[Local deviations]
\label{lem:lower-local-deviation}
For any prescribed sequence of $k$ interacting
pairs,
\begin{equation}
\label{eq:lower-local-bound}
    \frac{Z}{Z_{\mathrm H}}-1
    \geq
    \frac14\sum_{i\in V}u_i^{(k)}.
\end{equation}
\end{lemma}

\begin{proof}
For $1\leq |S|\leq n-1$, we have
\begin{equation*}
\begin{aligned}
    (2^{|S|}-1)
    \left(1-\frac{2^{|S|}}{2^n}\right)
    &\geq
    \frac12(2^{|S|}-1)
    \\
    &\geq
    \frac{|S|}{2}.
\end{aligned}
\end{equation*}
Moreover, the left-hand side vanishes for
$S=\emptyset$ and $S=V$.
Using the expression for the excess collision
probability derived above, we obtain
\begin{equation}
\label{eq:lower-intermediate}
\begin{aligned}
    \frac{Z}{Z_{\mathrm H}}-1
    &=
    \frac12
    \mathbb E\left[
    (2^{|S_k|}-1)
    \left(1-\frac{2^{|S_k|}}{2^n}\right)
    \right]
    \\
    &\geq
    \frac14
    \sum_{\emptyset\neq S\subsetneq V}
    |S|\Pr(S_k=S)
    \\
    &=
    \frac14
    \left(
    \mathbb E[|S_k|]
    -n\Pr(S_k=V)
    \right).
\end{aligned}
\end{equation}

By complement symmetry,
\begin{equation*}
\begin{aligned}
    \Pr(S_k=V)
    &=
    2^{-n}\Pr(S_k=\emptyset)
    \\
    &\leq
    2^{-n}\left(1-\Pr(S_k=V)\right),
\end{aligned}
\end{equation*}
which implies
\begin{equation*}
    \Pr(S_k=V)\leq\frac{1}{2^n+1}.
\end{equation*}
Substituting this inequality into
Eq.~\eqref{eq:lower-intermediate}, we obtain
\begin{equation*}
\begin{aligned}
    \frac{Z}{Z_{\mathrm H}}-1
    &\geq
    \frac14
    \left(
    \mathbb E[|S_k|]
    -\frac{n}{2^n+1}
    \right)
    \\
    &=
    \frac14
    \sum_{i\in V}
    \left(
    \Pr(i\in S_k)-\frac{1}{2^n+1}
    \right)
    \\
    &=
    \frac14\sum_{i\in V}u_i^{(k)}.
\end{aligned}
\end{equation*}
\end{proof}

We next establish how much these local deviations
can decrease under a single Haar-random two-qubit
gate.

\begin{lemma}[Single-gate update]
\label{lem:lower-single-gate}
Suppose that $n\geq3$ and the $(k+1)$th
two-qubit gate acts on the edge $e=\{i,j\}$.
Then,
\begin{equation}
\label{eq:lower-single-gate}
    u_i^{(k+1)}
    =
    u_j^{(k+1)}
    \geq
    \frac{1}{10}
    \left(u_i^{(k)}+u_j^{(k)}\right).
\end{equation}
For every $\ell\notin e$, we have
$u_\ell^{(k+1)}=u_\ell^{(k)}$.
\end{lemma}

\begin{proof}
For the interacting edge $e=\{i,j\}$, define
\begin{equation}
    p_a:=\Pr(|S_k\cap e|=a),
    \qquad a\in\{0,1,2\}.
\end{equation}
Here, $p_a$ denotes the probability that exactly
$a$ of the two interacting qubits belong to $S_k$.
Clearly, $p_0+p_1+p_2=1$.

By complement symmetry, we have
\begin{equation}
\label{eq:lower-pair-symmetry}
\begin{aligned}
    p_2
    &=
    \sum_{\substack{S\subseteq V\\
    S\cap e=\emptyset}}
    \Pr(S_k=S^c)
    \\
    &=
    \sum_{\substack{S\subseteq V\\
    S\cap e=\emptyset}}
    2^{2|S|-n}\Pr(S_k=S)
    \\
    &\geq
    2^{-n}p_0
    \\
    &=
    2^{-n}(1-p_1-p_2).
\end{aligned}
\end{equation}
Rearranging gives
\begin{equation}
\label{eq:lower-pair-inclusion}
    p_2\geq\frac{1-p_1}{2^n+1}.
\end{equation}

Using Eq.~\eqref{eq:lower-pair-inclusion}
and $n\geq3$, we obtain
\begin{equation}
\label{eq:lower-mixed-bound}
\begin{aligned}
    u_i^{(k)}+u_j^{(k)}
    &=
    \Pr(i\in S_k)+\Pr(j\in S_k)
    -\frac{2}{2^n+1}
    \\
    &=
    2p_2+p_1-\frac{2}{2^n+1}
    \\
    &\geq
    \frac{2(1-p_1)}{2^n+1}
    +p_1-\frac{2}{2^n+1}
    \\
    &=
    \left(1-\frac{2}{2^n+1}\right)p_1
    \\
    &\geq
    \frac34p_1.
\end{aligned}
\end{equation}

According to the transition rule in
Eq.~\eqref{eq:pre-chain}, both endpoints
remain in the subset with probability one
if both already belong to $S_k$, and enter
the subset together with probability $1/5$
if exactly one belongs to $S_k$.
Consequently,
\begin{equation*}
\begin{aligned}
    u_i^{(k+1)}
    &=
    u_j^{(k+1)}
    \\
    &=
    p_2+\frac15p_1-\frac{1}{2^n+1}
    \\
    &=
    \frac12
    \left(2p_2+p_1-\frac{2}{2^n+1}\right)
    -\frac3{10}p_1
    \\
    &=
    \frac12\left(u_i^{(k)}+u_j^{(k)}\right)
    -\frac3{10}p_1
    \\
    &\geq
    \left(\frac12-\frac3{10}\cdot\frac43\right)
    \left(u_i^{(k)}+u_j^{(k)}\right)
    \\
    &=
    \frac1{10}
    \left(u_i^{(k)}+u_j^{(k)}\right),
\end{aligned}
\end{equation*}
where the inequality follows from
Eq.~\eqref{eq:lower-mixed-bound}.
All other qubits remain unchanged under
the transition.
\end{proof}

%
\begin{proof}[Proof of Theorem~\ref{thm:lower-bound}]
We first fix an arbitrary sequence of interacting
pairs and subsequently average over their
distribution.

By Eq.~\eqref{eq:pre-initial-distribution},
for every $i\in V$ and $n\geq3$, we have
\begin{equation}
\label{eq:lower-initial}
    u_i^{(0)}
    =
    \frac13-\frac{1}{2^n+1}
    \geq\frac29.
\end{equation}
Lemma~\ref{lem:lower-single-gate} therefore
ensures that $u_i^{(k)}>0$ for every $i\in V$
and $k\geq0$.

Suppose that the $(k+1)$th gate acts on
$e=\{i,j\}$.
By Lemma~\ref{lem:lower-single-gate} and the
arithmetic--geometric mean inequality,
\begin{equation*}
\begin{aligned}
    u_i^{(k+1)}u_j^{(k+1)}
    &\geq
    \frac{1}{100}
    \left(u_i^{(k)}+u_j^{(k)}\right)^2
    \\
    &\geq
    \frac{1}{25}u_i^{(k)}u_j^{(k)}.
\end{aligned}
\end{equation*}
Since all other local deviations remain unchanged,
\begin{equation}
\label{eq:lower-product-update}
\begin{aligned}
    \prod_{\ell\in V}u_\ell^{(k+1)}
    &=
    u_i^{(k+1)}u_j^{(k+1)}
    \prod_{\ell\in V\setminus e}u_\ell^{(k)}
    \\
    &\geq
    \frac1{25}
    \prod_{\ell\in V}u_\ell^{(k)}.
\end{aligned}
\end{equation}
Importantly, this inequality holds independently
of the choice of the interacting pair.

Iterating Eq.~\eqref{eq:lower-product-update}
over $k$ gates and using
Eq.~\eqref{eq:lower-initial}, we obtain
\begin{equation}
\label{eq:lower-product}
\begin{aligned}
    \prod_{i\in V}u_i^{(k)}
    &\geq
    5^{-2k}\prod_{i\in V}u_i^{(0)}
    \\
    &\geq
    5^{-2k}\left(\frac29\right)^n.
\end{aligned}
\end{equation}

Applying Lemma~\ref{lem:lower-local-deviation}
and the arithmetic--geometric mean inequality
once more yields
\begin{equation}
\label{eq:lower-final-collision}
\begin{aligned}
    \frac{Z}{Z_{\mathrm H}}-1
    &\geq
    \frac14\sum_{i\in V}u_i^{(k)}
    \\
    &\geq
    \frac n4
    \left(\prod_{i\in V}u_i^{(k)}\right)^{1/n}
    \\
    &\geq
    \frac n4
    \left[
    5^{-2k}\left(\frac29\right)^n
    \right]^{1/n}
    \\
    &=
    \frac n{18}5^{-2k/n}.
\end{aligned}
\end{equation}
This establishes the desired collision probability
bound for any fixed sequence of $k$ interacting pairs.

We now allow the pairing schedule to be sampled
from an arbitrary distribution.
Let $\sigma$ denote a sampled schedule, with
$k_\sigma$ two-qubit gates and depth $d_\sigma$.
Let $Z_\sigma$ denote the mean collision probability
conditional on $\sigma$, so that
$Z=\mathbb E_\sigma[Z_\sigma]$.

Since the function $x\mapsto5^{-2x/n}$ is convex,
averaging Eq.~\eqref{eq:lower-final-collision}
over pairing schedules gives
\begin{align*}
    \frac{Z}{Z_{\mathrm H}}-1
    &=
    \mathbb E_\sigma\left[
        \frac{Z_\sigma}{Z_{\mathrm H}}-1
    \right]
    \\
    &\geq
    \frac{n}{18}
    \mathbb E_\sigma\left[
        5^{-2k_\sigma/n}
    \right]
    \\
    &\geq
    \frac{n}{18}
    5^{-2\mathbb E_\sigma[k_\sigma]/n}.
    \tag*{(by Jensen's inequality)}
\end{align*}
This proves Eq.~\eqref{eq:improved-collision-bound}.

Combining this result with
Lemma~\ref{lem:collision-design}, we obtain
\begin{equation*}
    \epsilon_{\mathrm{des}}
    \geq
    \frac{Z}{Z_{\mathrm H}}-1
    \geq
    \frac{n}{18}
    5^{-2\mathbb E[k]/n}.
\end{equation*}
Rearranging gives the expected gate count
lower bound
\begin{equation}
\label{eq:lower-final-gate}
    \mathbb E[k]
    \geq
    \frac n2
    \log_5\frac{n}{18\epsilon_{\mathrm{des}}}
    =
    \Omega\!\left(
        n\log\frac{n}{\epsilon_{\mathrm{des}}}
    \right).
\end{equation}

Since each layer contains at most $n/2$
two-qubit gates, every pairing schedule
satisfies $k_\sigma\leq nd_\sigma/2$.
Taking expectations therefore yields
\begin{align*}
    \mathbb E[d]
    &\geq
    \frac{2}{n}\mathbb E[k]
    \\
    &\geq
    \log_5\frac{n}{18\epsilon_{\mathrm{des}}}
    \\
    &=
    \Omega\!\left(
        \log\frac{n}{\epsilon_{\mathrm{des}}}
    \right).
\end{align*}
This completes the proof of
Theorem~\ref{thm:lower-bound}.
\end{proof}

{
For a fixed pairing schedule, applying Lemma~\ref{lem:lower-single-gate}
along a shortest input--output path of $D$ gates ending at qubit $i$
gives $\|\Phi_{\mathcal E}-\Phi_{\mathrm H}\|_\diamond
\geq P_i-P_{i,\mathrm H}\geq \tfrac13\,10^{-D}$,
recovering the precision-dependent lower bound of
Fefferman et al.~\cite{fefferman2024anti} for two-qubit Haar gates.
\par}

\section{Independent sampling of brickwork layers}
\label{app:independent-sampling}

In this section, we show that independently and uniformly sampling
the layers of a two-dimensional brickwork circuit
requires at least linear depth to form a
relative-error approximate unitary $2$-design.
Consider the four matchings
$H_0,H_1,V_0,V_1$ of a square lattice, corresponding
to the even and odd horizontal and vertical bonds.
In each layer, we independently and uniformly sample
one of the four matchings and apply independent
Haar-random two-qubit gates on its edges, as
illustrated in Fig.~\ref{fig1}(b).

\begin{proposition}[Independent sampling]
\label{prop:independent-sampling}
Consider the above ensemble of depth-$d$ random
circuits on $n$ qubits.
If the ensemble forms a relative-error
$\epsilon_{\mathrm{des}}$-approximate unitary $2$-design
for $0<\epsilon_{\mathrm{des}}<1$, then
\begin{equation}
\label{eq:independent-depth}
    d
    \geq
    \frac{\log(8/5)}{2\log 4}n
    =
    \Omega(n).
\end{equation}
\end{proposition}

\begin{proof}
As in Appendix~\ref{app:lower-bound}, we use
the collision probability to establish a
necessary condition for forming an approximate
unitary $2$-design.
For the fixed input state $\ket{0}^{\otimes n}$,
define the mean collision probability as
\begin{equation}
\label{eq:independent-collision}
    Z_0
    :=
    \mathbb E_{U\sim\mathcal E}
    \left[
    \sum_{x\in\{0,1\}^n}
    |\bra{x}U\ket{0^n}|^4
    \right].
\end{equation}
Applying the upper bound in
Eq.~\eqref{eq:intro-design} to two copies of
$\ket{0^n}$ and measuring both copies in the
computational basis gives
\begin{equation}
\label{eq:independent-design}
    \frac{Z_0}{Z_{\mathrm H}}
    \leq 1+\epsilon_{\mathrm{des}},
    \qquad
    Z_{\mathrm H}=\frac{2}{2^n+1}.
\end{equation}

The key observation is that independent sampling
allows the same matching to be selected repeatedly.
Let $M_k\in\{H_0,H_1,V_0,V_1\}$ denote the
matching selected in the $k$th layer.
The probability that the same matching is
selected in all $d$ layers is
\begin{equation}
\label{eq:independent-event}
\begin{aligned}
    \Pr(M_1=\cdots=M_d)
    &=
    \sum_{M\in\{H_0,H_1,V_0,V_1\}}
    \prod_{k=1}^d\Pr(M_k=M)
    \\
    &=
    4\left(\frac14\right)^d
    \\
    &=
    4^{1-d}.
\end{aligned}
\end{equation}

Suppose that a matching $M$ is selected in
all $d$ layers.
Since the product of independent Haar-random
unitaries is again Haar distributed, the
resulting circuit is equivalent in distribution
to a single layer of independent Haar-random
two-qubit gates acting on $M$.

We first compute the mean collision probability
of a single Haar-random two-qubit gate.
By Eq.~\eqref{eq:pre-pure}, we have
\begin{equation}
\label{eq:independent-local-collision}
\begin{aligned}
    &\mathbb E_{U\sim\mathrm H}
    \left[
    \sum_{x\in\{0,1\}^2}
    |\bra{x}U\ket{00}|^4
    \right]
    \\
    &=
    \sum_{x\in\{0,1\}^2}
    \bra{x,x}
    \frac{I+F}{4(4+1)}
    \ket{x,x}
    \\
    &=
    \sum_{x\in\{0,1\}^2}
    \frac{2}{4(4+1)}
    \\
    &=
    \frac25.
\end{aligned}
\end{equation}

Since the gates act independently on disjoint
pairs, the output distribution factorizes over
the edges of $M$.
Each unmatched qubit remains in $\ket{0}$ and
contributes a factor of one to the collision
probability.
Consequently,
\begin{equation}
\label{eq:independent-conditional}
\begin{aligned}
    &\mathbb E\left[
    \sum_{x\in\{0,1\}^n}
    |\bra{x}U\ket{0^n}|^4
    \,\middle|\,
    M_1=\cdots=M_d=M
    \right]
    =
    \prod_{e\in M}\frac25
    =
    \left(\frac25\right)^{|M|}
    \geq
    \left(\frac25\right)^{n/2},
\end{aligned}
\end{equation}
where the inequality follows from $|M|\leq n/2$.

Since the collision probability is nonnegative
for every circuit realization, retaining only
the contribution from circuits in which the
same matching is selected throughout gives
\begin{equation}
\label{eq:independent-lower}
\begin{aligned}
    Z_0
    &\geq
    \Pr(M_1=\cdots=M_d)
    \left(\frac25\right)^{n/2}
    \\
    &=
    4^{1-d}\left(\frac25\right)^{n/2}.
\end{aligned}
\end{equation}

Combining Eqs.~\eqref{eq:independent-design}
and~\eqref{eq:independent-lower}, we obtain
\begin{equation}
\label{eq:independent-ratio}
\begin{aligned}
    1+\epsilon_{\mathrm{des}}
    &\geq
    \frac{Z_0}{Z_{\mathrm H}}
    \\
    &\geq
    \frac{2^n+1}{2}
    4^{1-d}
    \left(\frac25\right)^{n/2}
    \\
    &=
    2(1+2^{-n})4^{-d}
    \left(\frac85\right)^{n/2}.
\end{aligned}
\end{equation}
Taking logarithms and rearranging yields
\begin{equation}
\begin{aligned}
    d
    &\geq
    \frac{n\log(8/5)}{2\log 4}
    +
    \frac{1}{\log 4}
    \log\left(
    \frac{2(1+2^{-n})}{1+\epsilon_{\mathrm{des}}}
    \right)
    \\
    &\geq
    \frac{\log(8/5)}{2\log 4}n,
\end{aligned}
\end{equation}
where the last inequality follows from
$0<\epsilon_{\mathrm{des}}<1$.
\end{proof}

The origin of this linear-depth lower bound
can be understood from
Eq.~\eqref{eq:independent-ratio}.
At logarithmic depth, the probability of
selecting the same matching throughout the
circuit decreases only polynomially with $n$.
However, the collision probability conditioned
on this event is exponentially larger than
its Haar value.
Consequently, even these rare circuit
realizations prevent the ensemble from
forming a relative-error approximate unitary
$2$-design at logarithmic depth.

This argument applies to open boundary conditions
and to periodic boundary conditions with even
side lengths.

\section{Numerical simulation}

In Fig.~\ref{fig1}(c) of the main text, we compute the relative design error exactly using
the method developed in Ref.~\cite{belkin2025apparent}.
In particular, we employ the characterization of the
multiplicative error given in Eq.~(59) therein,
which reduces the optimization over arbitrary
two-copy experiments to a finite maximization over
the eigenspaces of the local swap operators.

We consider a $4\times4$ square lattice with periodic
boundary conditions, ensuring that every layer
contains eight independent Haar-random two-qubit gates.
For the fixed cycle, we repeatedly apply the four
matchings in a prescribed order.
For independent sampling, we average the second-moment
operators of the four matchings at each layer.

To reduce the computational cost, we exploit the
pairwise structure of the Haar twirling channel
following Appendix~C of
Ref.~\cite{belkin2025apparent}. Recall that each local swap operator $F_i$ has two
eigenvalues $x_i\in\{+1,-1\}$, giving rise to
$2^n$ possible configurations.
For a Haar-random two-qubit gate acting on an edge
$e=\{i,j\}$, however, the corresponding twirling
channel depends only on the eigenvalue of the
two-qubit swap operator $F_iF_j$.
Consequently, the four possible configurations
of an interacting pair can be grouped into two
classes,
\begin{equation}
\begin{aligned}
    x_i x_j=+1
    &\quad\Longleftrightarrow\quad
    (x_i,x_j)\in\{(+,+),(-,-)\},\\
    x_i x_j=-1
    &\quad\Longleftrightarrow\quad
    (x_i,x_j)\in\{(+,-),(-,+)\}.
\end{aligned}
\end{equation}

Since each matching $M$ contains $n/2$ disjoint
pairs, this reduces the number of configurations
from $2^n$ to $2^{n/2}$.
Furthermore, the global swap eigenvalue is
preserved throughout the circuit and satisfies
\begin{equation}
    \prod_{\{i,j\}\in M}x_i x_j
    =
    \prod_{i=1}^n x_i.
\end{equation}
Fixing the global swap eigenvalue determines
the last pair eigenvalue from the remaining
$n/2-1$ pair eigenvalues.
Thus, each global swap sector contains
$2^{n/2-1}$ configurations per matching.

For the fixed cycle, we retain the configurations
of a single matching at each layer, whereas
independent sampling requires us to track the
configurations of all four matchings simultaneously.
For the $4\times4$ lattice considered here,
the resulting transfer matrices have dimensions
$128\times128$ and $512\times512$, respectively.

The matrix dimensions depend only on the system
size and remain unchanged as the circuit depth
increases.
Each additional layer requires one matrix
multiplication.
Using standard dense matrix multiplication,
the number of arithmetic operations required to
evaluate the design error at all depths up to $d$
is bounded by
\begin{equation}
    O(n2^n+d2^{3n/2}),
\end{equation}
where the first term accounts for the initial
enumeration of local swap configurations.
The computation requires $O(2^n)$ working
matrix entries.
Thus, the computational cost grows exponentially
with the number of qubits, while the number of
matrix multiplications grows linearly with the
circuit depth. For the $16$-qubit system considered in
Fig.~\ref{fig1}(c), our Python implementation
computes the design errors of both ensembles
for all depths up to $20$ in approximately
$46$ seconds on an Apple M3 Pro processor.

\end{document}